\documentclass[11pt]{article}

\usepackage[margin=1in]{geometry}

\usepackage{mathtools}
\usepackage{amssymb}
\usepackage{amsthm}
\usepackage{bm}

\usepackage{graphicx}
\usepackage{booktabs}
\usepackage{multirow}
\usepackage{longtable}
\usepackage{caption}
\usepackage{subcaption}

\graphicspath{{./images/}}

\usepackage[authoryear,round]{natbib}

\usepackage{fancyhdr}
\usepackage[
colorlinks=true,
linkcolor=blue,
citecolor=blue,
urlcolor=blue
]{hyperref}

\theoremstyle{plain}
\newtheorem{theorem}{Theorem}[section]
\newtheorem{lemma}[theorem]{Lemma}
\newtheorem{proposition}[theorem]{Proposition}

\theoremstyle{definition}

\newtheorem{assumption}[theorem]{Assumption}

\theoremstyle{remark}

\title{Low-Rank Precision-Based Adjustment for Variable Selection in Cox Regression}
\author{%
	Hong Li\textsuperscript{1}
	\quad
	Jianxin Pan\textsuperscript{2,*}\\[0.6em]
	\small \textsuperscript{1}Department of Mathematics,
	Sichuan University, Chengdu, China\\[0.3em]
	\small \textsuperscript{2}Guangdong Provincial Key Laboratory of\\
	\small Interdisciplinary Applications of Data Science and Technology,\\
	\small Beijing Normal-Hong Kong Baptist University,
	Zhuhai, Guangdong, China\\[0.5em]
	\small \textsuperscript{*}Corresponding author
}

\date{}

\begin{document}
	
\maketitle

\begin{abstract}
	High-dimensional variable selection is complicated
	by dependence arising from both shared latent
	variation and conditional associations among
	observed covariates. Adjusting for leading
	covariance directions may therefore obscure
	sparse regression signals. We propose a
	precision-based adjustment strategy that
	constructs scores from the low-rank component
	of the precision decomposition in a
	latent-variable Gaussian graphical model.
	We show that the adjustment loadings span
	the space of latent factor loadings weighted
	by the conditional precision matrix.
	Applying this strategy to Cox regression,
	we develop LVGGM-Cox. Under suitable conditions,
	we establish adjustment-space recovery,
	stability of the profiled Cox information matrix,
	coefficient estimation bounds and signed
	support recovery. Simulations show improved
	support recovery over FarmHazard-L for clustered
	active covariates while retaining the benefits
	of conventional factor adjustment under
	factor-driven dependence. In METABRIC,
	LVGGM-Cox selected 27 genes, compared with
	38 for FarmHazard-L and 45 for Cox--Lasso,
	with comparable mean held-out discrimination.
\end{abstract}

\section{Introduction}
\label{s:intro}

We study variable selection in Cox proportional hazards
regression with right-censored outcomes and high-dimensional
baseline covariates. Covariate dependence may arise from
shared low-dimensional variation, conditional associations
among observed variables, or both, complicating the
identification of individual covariates associated with the
event hazard. The Cox model provides a standard framework
for right-censored survival data
\citep{cox1972regression,cox1975partial,andersen1982cox}.
Penalized Cox methods encourage sparse coefficients
\citep{tibshirani1997lasso,fan2002variable}, and their
estimation and selection properties have been studied
under suitable regularity conditions
\citep{bradic2011regularization,huang2013oracle,kong2014non}.

Factor adjustment offers one strategy for handling
covariate dependence before selecting individual
variables. In linear regression, \citet{kneip2011factor}
combined principal-component information with
individual covariates. FarmSelect uses estimated
factors as unpenalized adjustment variables and
applies sparse regularization to idiosyncratic-component
coefficients \citep{fan2020factor}; FarmHazard
extends this strategy to Cox regression
\citep{bayle2022factor}.

An important consideration is the choice of
adjustment space. Leading covariance directions
can reflect both shared latent variation and
conditional associations among observed covariates.
When these sources coexist, adjustment based on
dominant marginal variation may also capture
directions informative about individual covariate
effects. This motivates an alternative construction
that distinguishes the two sources of dependence
at the precision-matrix level.

The latent-variable Gaussian graphical model (LVGGM)
provides a structural basis for this alternative.
Under suitable Gaussian and sparsity assumptions, the
marginal precision matrix admits a sparse-minus-low-rank
decomposition \citep{chandrasekaran2012latent}.
The sparse component represents conditional associations
among observed covariates given the latent variables,
whereas the low-rank component summarizes the effect of
marginalizing over them. We use the low-rank component
to construct covariate-derived adjustment scores through
a canonical Gaussian representation. The resulting
adjustment space need not coincide with the leading
covariance space used in conventional factor adjustment.

We propose LVGGM-Cox, a precision-based adjustment
method for high-dimensional variable selection in
Cox regression. The central idea is to construct
an adjustment space that reflects the low-rank
latent structure while explicitly accounting for
sparse conditional associations among observed
covariates. The main contributions of this paper
are threefold.

First, we establish a structural connection between
latent-variable precision decomposition and
covariate adjustment in sparse regression.
Using the Woodbury matrix identity, we characterize
how conditional dependence and latent variation
jointly determine the marginal covariance structure.
We then derive precision-based adjustment scores
through a canonical Gaussian representation.
This construction connects conventional
factor adjustment with a broader class of
adjustment spaces informed by conditional
dependence.

Second, we develop theoretical guarantees for
the proposed estimator. Starting from an
operator-norm accuracy bound for the estimated
low-rank precision component, we establish
recovery of the adjustment-score space and
control the resulting residualized-design error.
We further characterize how these first-stage
errors affect the Cox partial-likelihood score
and profiled information matrix. Under suitable
regularity conditions, we obtain coefficient
estimation bounds and asymptotic exclusion of
false positives. An additional minimum-signal
condition yields signed support recovery of the
original Cox coefficient vector.

Third, we demonstrate the benefits of
precision-derived adjustment across distinct
dependence structures. In a sparse-precision
setting with clustered active covariates,
LVGGM-Cox improves upon FarmHazard-L and
performs comparably to Cox--Lasso. Under
factor-driven dependence, it retains the
selection benefits of FarmHazard-L, achieving
substantially higher exact support recovery
and lower false discovery rates than
Cox--Lasso. In the METABRIC analysis,
LVGGM-Cox selects fewer genes than both
competing methods while achieving comparable
mean held-out discrimination.

As a secondary extension, we investigate
whether the conditional-dependence network
estimated from the sparse precision component
provides additional benefits through
graph-Laplacian regularization
\citep{li2008network,li2010variable,
	sun2014network,zhang2013network,
	verissimo2016degreecox}.
The extension is described in the
Supplementary Material and evaluated
separately from the main estimator.

The remainder of the paper is organized as follows.
Section~\ref{sec:motivation} motivates
precision-based adjustment by examining the
relationship between covariate dependence,
adjustment-space construction, and sparse selection.
Section~\ref{sec:model} presents the proposed
estimator and its LVGGM-based construction.
Section~\ref{sec:theory} establishes the theoretical
results.
Sections~\ref{sec:simulation} and~\ref{sec:real_data}
report the simulation study and real data analysis,
respectively.
Section~\ref{sec:discussion} discusses limitations
and directions for further research.

We use the following norm conventions throughout the main text and the Supplementary Material.
For a matrix $M$, let $\|M\|_{\max}$ denote its largest absolute
entry, $\|M\|_{\mathrm{op}}$ its spectral norm, and
$\|M\|_\infty$ its maximum absolute row sum. For a vector $v$,
$\|v\|_\infty$ denotes its largest absolute entry.

\section{Motivation for Precision-Based Adjustment}
\label{sec:motivation}

Strong covariate dependence can complicate sparse
selection by making inactive variables difficult
to distinguish from active ones. A complementary
consideration is that adjustment for dominant
covariance directions can affect the information
available for identifying individual covariate
effects. We examine these two mechanisms and
motivate adjustment based on low-rank precision
structure.

\medskip

\noindent\textbf{Shared variation and sparse selection.}

The irrepresentable condition provides a useful
perspective on the role of covariate dependence
in Lasso variable selection
\citep{zhao2006model,fan2020factor}.
Consider the equicorrelated covariance matrix
$$
\Sigma=(1-\rho)I_p+\rho\mathbf 1_p\mathbf 1_p^\top,
\qquad 0\leq\rho<1.
$$
For an active set of size $s$, direct calculation
gives the population covariance analogue of
the sign-uniform irrepresentability measure:
$$
\left\|
\Sigma_{\mathcal S^c\mathcal S}
\Sigma_{\mathcal S\mathcal S}^{-1}
\right\|_\infty
=
\frac{s\rho}{1-\rho+s\rho},
$$
where $\mathcal S$ denotes the active set. The corresponding margin decreases as the
correlation increases or, for positive correlation,
as the active-set size increases.
In Cox regression, the analogous condition
involves the partial-likelihood information
matrix \citep{bayle2022factor}.
Adjustment for shared variation provides one
strategy for mitigating dependence between
active and inactive covariates.

\medskip

\noindent\textbf{Covariance and precision perspectives.}

Factor-adjusted methods commonly use leading
principal components to estimate shared variation
\citep{fan2020factor,bayle2022factor}.
These directions summarize dominant marginal
variation, which can arise from both latent
factors and conditional associations among
observed covariates.

To characterize the relationship between these
sources of dependence, consider the latent-variable
precision decomposition \citep{chandrasekaran2012latent},
$$
\Sigma^{-1}=S-AA^\top\succ0,
$$
where $S$ is sparse and $A$ has low column
dimension. By the Woodbury matrix identity,
$$
\Sigma
=
S^{-1}
+
S^{-1}A
(I-A^\top S^{-1}A)^{-1}
A^\top S^{-1}.
$$
The marginal covariance combines the conditional
covariance $S^{-1}$ with a low-rank contribution
induced by latent variables.

An equivalent factor-covariance representation
is obtained by defining
$$
B
=
S^{-1}A
(I-A^\top S^{-1}A)^{-1/2}.
$$
Then
$$
\Sigma=S^{-1}+BB^\top,
\qquad
\operatorname{col}(B)
=
\operatorname{col}(S^{-1}A),
$$
where $\operatorname{col}(M)$ denotes the column space
of a matrix $M$. Consequently,
$$
\operatorname{col}(A)
=
\operatorname{col}(SB).
$$
This identity gives precision-derived adjustment
a direct interpretation: its loading space is
obtained by weighting the latent covariance
loadings by the conditional precision matrix.
The weighting incorporates conditional associations
among observed covariates into the construction
of the adjustment directions.

When $S$ is proportional to the identity and
$A$ has full column rank, the precision-derived
loading space coincides with the leading
covariance eigenspace of the corresponding
dimension. Under more general conditional
dependence structures, the two spaces can differ.

\medskip

\noindent\textbf{Localized dependence and individual
	covariate effects.}

A simple example illustrates how localized
conditional dependence can generate a prominent
covariance direction. Consider a group of
$s$ strongly connected covariates with conditional
precision block
$$
S_{\mathcal S\mathcal S}
=
aI_s+w(sI_s-\mathbf 1_s\mathbf 1_s^\top),
\qquad a,w>0,
$$
and suppose that this block is disconnected
from the remaining covariates in the conditional
precision matrix. Its inverse is
$$
S_{\mathcal S\mathcal S}^{-1}
=
\frac{1}{a+sw}I_s
+
\frac{w}{a(a+sw)}
\mathbf 1_s\mathbf 1_s^\top.
$$

The variance along the normalized group-average
direction is therefore $1+sw/a$ times that
along any orthogonal contrast direction.
Thus, a prominent covariance direction can
arise entirely from localized conditional
dependence, even in the absence of latent factors.

Now suppose that this group constitutes the
active set and that its coefficients are equal
to $b\ne0$. Write
$$
\beta^*=b\sqrt{s}\,v,
\qquad
v=\mathbf 1_{\mathcal S}/\sqrt{s},
$$
where $\mathbf 1_{\mathcal S}$ is the active-set
indicator vector in the original covariate space.
Let $X$ denote the design matrix and $P_Z$ the
orthogonal projection onto a retained adjustment
space. If this space contains the group-average
score $Xv$, the residualized design satisfies
$$
R\beta^*
=
(I_n-P_Z)X\beta^*
=
0.
$$
The original linear predictor can then be
represented entirely by the unpenalized
adjustment scores. Consequently, predictive
information can be preserved while the
information available for identifying
individual covariate effects is reduced.

More generally, substantial overlap between
an adjustment space and a sparse signal
direction can reduce the curvature of the
profiled partial likelihood along that direction.
This observation connects adjustment-space
construction directly to the information
conditions developed in Section~\ref{sec:theory}.

These considerations motivate an adjustment
strategy that distinguishes low-rank latent
structure from sparse conditional dependence
before constructing the adjustment space.
The following section develops this strategy
through a canonical Gaussian representation.

\section{Model}
\label{sec:model}

\subsection{Cox Model and Partial Likelihood}
\label{subsec:cox_setup}

For subject $i=1,\ldots,n$, let $T_i$ and $C_i$ denote the event and censoring times, respectively, and let $X_i\in\mathbb R^p$ be a vector of baseline covariates. The censoring time includes administrative
censoring at the fixed study end $\tau<\infty$.
We observe $Y_i=T_i\wedge C_i$ and $\delta_i=\mathrm{I}\{T_i\leq C_i\}.$
We assume that the subjects are independent and
identically distributed and that the event and censoring
times are conditionally independent given the covariates.

We consider the Cox proportional hazards model
$$
\lambda(t\mid X_i)
=
\lambda_0(t)\exp(X_i^\top\beta^*),
\qquad
0\leq t\leq\tau,
$$
where $\lambda_0(t)$ is an unspecified baseline hazard
and $\beta^*\in\mathbb R^p$ is the coefficient vector
in the original covariate parameterization.

Let $X\in\mathbb R^{n\times p}$ be the design matrix
whose ith row is $X_i^\top$. At an observed event time, the risk set is
$\mathcal R_i=\{j:Y_j\geq Y_i\}.$ Assuming no tied event times, the Cox log-partial likelihood for a vector of linear predictors
$\eta=(\eta_1,\ldots,\eta_n)^\top$ is
$$
\ell_n(\eta)
=
\sum_{i=1}^n
\delta_i
\left[
\eta_i-
\log\left\{
\sum_{j\in\mathcal R_i}\exp(\eta_j)
\right\}
\right].
$$
For the original Cox model, the linear predictor is
$\eta=X\beta$. When event times are tied, we use Efron's approximation
to the partial likelihood \citep{efron1977efficiency}.

For the subsequent estimation and score construction,
we use centered covariates and continue to denote
the resulting design matrix by $X$.

\subsection{Main Precision-Based Adjustment Estimator}
\label{subsec:main_estimator}

Our main estimator combines an adjustment space derived
from low-rank precision structure with sparse selection
of residualized covariates. We first present the
estimation criterion and then describe the construction
of its design blocks.

Let $\widetilde A\in\mathbb R^{p\times q_n}$ be an
effective loading matrix constructed from the estimated
low-rank LVGGM precision component, as detailed in
Section~\ref{subsec:lvgm_scores}. Define the adjustment-score matrix by
$\widetilde Z=-X\widetilde A.$

When the score block is nonempty, its retained columns
have full rank, and we define
$$
\widetilde C
=
(\widetilde Z^\top\widetilde Z)^{-1}
\widetilde Z^\top X,
\qquad
\widehat R
=
X-\widetilde Z\widetilde C.
$$
The augmented linear predictor is
$$
\eta(\alpha,\beta)
=
\widetilde Z\alpha+\widehat R\beta,
\qquad
\alpha\in\mathbb R^{q_n},
\quad
\beta\in\mathbb R^p.
$$
The proposed precision-adjusted Cox--Lasso
estimator, hereafter referred to as LVGGM-Cox,
is defined by
$$
(\widehat\alpha_{\mathrm L},
\widehat\beta_{\mathrm L})
\in
\underset{\alpha\in\mathbb R^{q_n},\,
	\beta\in\mathbb R^p}{\operatorname{argmin}}
\left\{
-\frac{1}{n}
\ell_n\bigl(\widetilde Z\alpha+\widehat R\beta\bigr)
+
\lambda_1\|\beta\|_1
\right\},
\qquad
\lambda_1\geq0.
$$

The adjustment-score coefficients are unpenalized
nuisance parameters, whereas the residualized covariate
coefficients are penalized for variable selection.
When no adjustment direction is retained, the score
block is empty, we set $\widehat R=X$, and the
criterion reduces to Cox--Lasso.

The method follows the augmented-regression strategy
of factor-adjusted selection
\citep{fan2020factor,bayle2022factor}.
Its distinguishing feature is the construction
of the adjustment space from the low-rank
component of an LVGGM precision decomposition
rather than from leading covariance directions.
The following subsections describe this
construction and its parameter interpretation.

\subsection{LVGGM Precision Decomposition}
\label{subsec:lvgm_decomposition}

We now describe the first-stage decomposition used to
construct the adjustment loading matrix.
Suppose that the observed covariates and a
low-dimensional set of latent variables are jointly
Gaussian. If the conditional precision matrix of the
observed covariates given the latent variables is
sparse, their marginal precision matrix admits a
sparse-minus-low-rank decomposition
\citep{chandrasekaran2012latent}:
$$
\Theta_O
=
\Sigma_O^{-1}
=
\underbrace{K_{OO}}_{S}
-
\underbrace{K_{OH}K_{HH}^{-1}K_{HO}}_{L}
=
S-L.
$$
Here, $O$ and $H$ index the observed and latent
variables, respectively, and $K$ denotes their
joint precision matrix. The sparse component $S$ describes conditional
dependence among observed covariates given the latent
variables. The positive-semidefinite, low-rank
component $L$ summarizes the effect of marginalizing
over the latent variables.

Given the empirical covariance matrix $\widehat\Sigma_O$, we estimate the components by penalized likelihood:
$$
\begin{aligned}
	(\widehat S,\widehat L)
	\in
	\underset{S-L\succ0,\;L\succeq0}{\operatorname{argmin}}
	\Bigl[
	&-\log\det(S-L)
	+
	\operatorname{tr}\{
	\widehat\Sigma_O(S-L)
	\}
	+
	\lambda_{\mathrm{LV}}\|S\|_1
	+
	\gamma_{\mathrm{LV}}\operatorname{tr}(L)
	\Bigr],
\end{aligned}
$$
where $\|S\|_1=\sum_{j,k}|S_{jk}|.$

The two penalties promote sparsity in the
conditional precision component and low rank
in the latent component, respectively.
Joint estimation of these components allows
the construction of adjustment directions
to account explicitly for sparse conditional
dependence among observed covariates.
The estimated low-rank component is used
to construct the adjustment space described
below. The estimated sparse component can
additionally be used for optional network
regularization.

\subsection{Construction of the Precision-Based Adjustment Space}
\label{subsec:lvgm_scores}

We construct adjustment scores from the low-rank
precision component, retain an effective score space,
and residualize the covariates against that space.

\medskip

\noindent\textbf{Canonical Gaussian Representation.}
\label{sec:lvgm_motivation}

The low-rank component admits a factorization
$$
L
=
K_{OH}K_{HH}^{-1}K_{HO}
=
AA^\top.
$$
Because the latent precision block is positive definite, the rank of $L$ equals the rank of $K_{OH}$ and is at most the number of original
latent variables. It describes the dimension of latent influence
visible through the observed covariates. For adjustment purposes, the relevant object is
the low-rank loading space identified by the
decomposition rather than the original latent
coordinate system.

To construct adjustment scores from the
low-rank component, we introduce an auxiliary
latent vector $H_i^{\mathrm{can}}$.
Consider a centered joint Gaussian representation
of $X_i$ and $H_i^{\mathrm{can}}$ with
precision matrix
$$
K_{\mathrm{can}}
=
\begin{pmatrix}
	S&A\\
	A^\top&I
\end{pmatrix}.
$$
Its observed-variable Schur complement is
$$
S-AA^\top=S-L=\Theta_O.
$$
Thus, the representation has the same observed
marginal precision matrix.
For its canonical latent vector, the conditional
mean satisfies
$$
E(H_i^{\mathrm{can}}\mid X_i)
=
-A^\top X_i.
$$
This conditional mean provides a statistical
interpretation of the precision-derived
adjustment scores. For the observed design
matrix, the corresponding score matrix is
$$
Z=-XA.
$$

This score space also admits an interpretation
under the equivalent factor representation
in Section~\ref{sec:motivation}.
In particular, consider
$$
X_i=BF_i+\varepsilon_i,
$$
where $F_i$ and $\varepsilon_i$ are independent
centered Gaussian vectors with covariance
matrices $I$ and $S^{-1}$, respectively.
The conditional factor mean is
$$
E(F_i\mid X_i)
=
(I+B^\top SB)^{-1}B^\top SX_i.
$$
Since $$\operatorname{col}(A)=\operatorname{col}(SB)$$,
the resulting conditional factor means span
the same score space as the proposed adjustment:
$$
\operatorname{col}\{XSB(I+B^\top SB)^{-1}\}
=
\operatorname{col}(XA).
$$
Thus, the proposed adjustment space coincides
with the space spanned by the optimal mean-square
predictors of the latent factors. This property
is not generally guaranteed by PCA, whose
directions are chosen to maximize explained
marginal variance.

An important feature of this construction is
that the adjustment space is invariant to
the choice of canonical latent coordinates.
For any orthogonal matrix $Q$, the alternative
factorization
$$
L=(AQ)(AQ)^\top
$$
produces the score matrix
$$
Z_Q=-XAQ=ZQ.
$$
Consequently,
$$
P_{Z_Q}=P_Z,
\qquad
(I_n-P_{Z_Q})X=(I_n-P_Z)X.
$$
The proposed adjustment therefore depends
on the low-rank precision component through
its induced score space rather than on a
particular choice of latent coordinates.
Together with the conditional precision
weighting established in
Section~\ref{sec:motivation}, this invariance
provides a structural basis for constructing
adjustment scores from the estimated
low-rank component.

\medskip

\noindent\textbf{Estimated Scores and Effective Score Space.}

Write the eigendecomposition of the estimated
low-rank component as
$$
\widehat L
=
\sum_{a=1}^{p}
\widehat\lambda_a
\widehat u_a\widehat u_a^\top,
\qquad
\widehat\lambda_1\geq\cdots\geq
\widehat\lambda_p\geq0.
$$
For an eigenvalue threshold $\tau_L\geq0$, retain
the directions whose eigenvalues exceed the threshold.
Let
$
\widehat r
=
\sum_{a=1}^{p}
\mathrm{I}\{\widehat\lambda_a>\tau_L\},
$
and let $\widehat U_r$ and $\widehat\Lambda_r$
contain the retained eigenvectors and eigenvalues.
Define
$$
\widehat L_r
=
\widehat U_r\widehat\Lambda_r\widehat U_r^\top
=
\widehat A\widehat A^\top,
\qquad
\widehat A
=
\widehat U_r\widehat\Lambda_r^{1/2}.
$$
The corresponding fitted canonical representation
has joint precision
$$
\widehat K_{\mathrm{can}}
=
\begin{pmatrix}
	\widehat S&\widehat A\\
	\widehat A^\top&I_{\widehat r}
\end{pmatrix}.
$$

It is positive definite because spectral truncation
gives
$
\widehat S-\widehat L_r
\succeq
\widehat S-\widehat L
\succ0.
$
Under this fitted representation, the canonical
conditional mean is $-\widehat A^\top X_i$. We therefore define the raw score matrix by
$$
\widehat Z=-X\widehat A.
$$

The realized score columns may be linearly dependent
or numerically unstable.
To retain an effective score block, take the
singular-value decomposition
$$
\widehat Z=U_ZD_ZV_Z^\top,
\qquad
d_1\geq d_2\geq\cdots\geq0.
$$
For a relative tolerance $\tau_{\mathrm{svd}}\geq0$, define
$
\mathcal I_Z
=
\{k:d_k>\tau_{\mathrm{svd}}d_1\},
$
and
$
q_n=|\mathcal I_Z|.
$
Let $V_{Z,\mathrm{eff}}$ contain the right singular
vectors indexed by this set.
The effective loading and score matrices are
$$
\widetilde A
=
\widehat A V_{Z,\mathrm{eff}},
\qquad
\widetilde Z
=
\widehat Z V_{Z,\mathrm{eff}}
=
-X\widetilde A.
$$
The retained score block has full column rank.
If no direction survives the eigenvalue threshold,
or if no positive singular value survives the
relative threshold, the score block is empty.

\medskip

\noindent\textbf{Residualization and Parameter Interpretation.}
\label{subsec:lvgm_augmented_predictor}

Using the score block defined above, the
residualization in
Section~\ref{subsec:main_estimator} satisfies
$$
X=\widetilde Z\widetilde C+\widehat R,
\qquad
\widetilde Z^\top\widehat R=0.
$$
Each residualized column remains indexed by its
original covariate and is orthogonal to the retained
score space under the ordinary sample inner product.

For any covariate coefficient vector,
the decomposition implies
$$
X\beta
=
\widetilde Z(\widetilde C\beta)
+
\widehat R\beta.
$$
Consequently, the original Cox predictor is contained
in the augmented parameterization under the
restriction $\alpha=\widetilde C\beta.$ For estimation, this restriction is relaxed: the score coefficients are free, unpenalized adjustment parameters, while the residualized covariate
coefficients are penalized. The augmented estimator also admits an equivalent
profile-likelihood interpretation. Since
$$
\begin{aligned}
	\widetilde Z\alpha+\widehat R\beta
	=
	\widetilde Z\alpha+
	(X-\widetilde Z\widetilde C)\beta
	=
	X\beta+
	\widetilde Z(\alpha-\widetilde C\beta),
\end{aligned}
$$
for any fixed coefficient vector $\beta$,
$$
\begin{aligned}
	\inf_{\alpha}
	\left\{
	-\frac1n
	\ell_n(\widetilde Z\alpha+\widehat R\beta)
	\right\}
	=
	\inf_{\gamma}
	\left\{
	-\frac1n
	\ell_n(X\beta+\widetilde Z\gamma)
	\right\}.
\end{aligned}
$$
Thus, the penalized coefficient estimator
depends on the adjustment scores through
their column space. Residualization provides
an orthogonal design representation, while
profiling accounts for the unpenalized effects
associated with the precision-derived
adjustment space.

\subsection{Optional Network Regularization}
\label{subsec:graph_laplacian_penalty}

The sparse component of the LVGGM
decomposition provides an estimated
conditional-dependence network among
observed covariates. As a secondary extension,
we investigate whether incorporating this
network into the penalization of individual
covariate coefficients improves variable
selection.

Specifically, we augment the LVGGM-Cox
criterion with a normalized graph-Laplacian
penalty constructed from estimated absolute
conditional partial correlations
\citep{li2008network,li2010variable}.
The resulting estimator, denoted by
LVGGM-Cox+Graph, encourages similar
degree-scaled coefficients across connected
covariates. Its construction is detailed in
Supplementary Section~\ref{sec:graph_extension}.

We evaluate this extension separately to
distinguish the contribution of adjustment-space
construction from the incremental benefit
of network-based coefficient regularization.
The theoretical analysis below focuses on
LVGGM-Cox without the additional graph penalty.

\section{Theoretical Properties}
\label{sec:theory}

We establish estimation and variable-selection
guarantees for the proposed LVGGM-Cox estimator.
The analysis links low-rank precision estimation
to adjustment-space recovery, the stability
of the profiled Cox information matrix, and
support recovery for the original sparse Cox
coefficient vector.

Proofs and detailed regularity conditions are
provided in the Supplementary Material.
Throughout this section, the superscript
\textsuperscript{*} denotes a true or oracle
quantity. Oracle designs and empirical
information matrices may depend on the
observed covariates.

\subsection{Accuracy of the Adjustment Space}
\label{subsec:theory_first_stage}

Our analysis starts from an operator-norm
accuracy bound for the estimated low-rank
precision component. Such bounds have been
established for latent-variable graphical
models under suitable structural and sampling
conditions \citep{chandrasekaran2012latent}.

Suppose that the population low-rank component
has rank $r=\operatorname{rank}(L^*)$,
where $1\leq r<p$, and let $\lambda_r^*=\lambda_r(L^*)>0$.
Assume that, for a deterministic sequence
$\delta_{L,n}\geq0$,
$$
P\left\{
\|\widehat L-L^*\|_{\mathrm{op}}
\leq\delta_{L,n}
\right\}\longrightarrow1,
\qquad
e_{L,n}:=
\frac{\delta_{L,n}}{\lambda_r^*}
\longrightarrow0.
$$
Suppose also that the eigenvalue threshold
satisfies $\delta_{L,n}<\tau_L<\lambda_r^*-\delta_{L,n}$
for all sufficiently large sample sizes.

Let the eigendecomposition of the population
low-rank component be $L^*=U_r^*\Lambda_r^*(U_r^*)^\top$.
Define the oracle loading matrix, adjustment
scores and residualized design by
$$
A^*=U_r^*(\Lambda_r^*)^{1/2},
\qquad
Z^*=-XA^*,
\qquad
R^*=(I_n-P_{Z^*})X.
$$
The corresponding estimated designs are defined
in Sections~\ref{subsec:lvgm_scores}.

\begin{proposition}[Recovery of the adjustment space]
	\label{prop:main_adjustment_space}
	
	Under the preceding conditions and the
	restricted-design and bounded-eigenvalue-ratio
	conditions in the Supplementary Material,
	$$
	P(q_n=r)\longrightarrow1.
	$$
	Moreover, there exists a fixed constant
	$C<\infty$ such that, with probability
	tending to one,
	$$
	\|P_{\widetilde Z}-P_{Z^*}\|_{\mathrm{op}}
	\leq Ch_n,
	\qquad
	\max_{1\leq j\leq p}
	\frac{\|\widehat R_{\cdot j}-R_{\cdot j}^*\|_2}
	{\sqrt n}
	\leq CM_Xh_n,
	$$
	where
	$
	h_n=
	\left(1+\sqrt{\frac{\lambda_1^*}{\lambda_r^*}}\right)
	e_{L,n}
	=O(e_{L,n}),
	$
	and $M_X$ bounds the normalized column
	norms of the covariate matrix.
	
\end{proposition}

Proposition~\ref{prop:main_adjustment_space}
shows that the relative operator-norm accuracy
of the low-rank precision estimate governs the
recovery of the adjustment space. The same
rate, up to the covariate scale factor,
controls the columnwise error of the
residualized design. These bounds provide
the basis for studying the effect of
first-stage estimation on the Cox partial
likelihood.

\subsection{Stability of the Profiled Cox Information}
\label{subsec:theory_cox_conditions}

Sparse estimation depends on the information
available for estimating the original Cox
coefficients after accounting for the
unpenalized adjustment scores. We therefore
study the profiled information matrix of the
score-augmented Cox model.

For the analysis, the estimated and oracle
score spaces are represented by scaled
orthonormal bases. This reparameterization
leaves the fitted linear predictors and the
penalized coefficient estimator unchanged.

Let the oracle Hessian of the normalized
negative Cox partial log-likelihood, evaluated
at the true linear predictor, be partitioned as
$$
\mathcal H_n^*
=
\begin{pmatrix}
	A_n^* & (B_n^*)^\top\\
	B_n^* & C_n^*
\end{pmatrix},
$$
where the first block corresponds to the
adjustment-score coefficients. The oracle
profiled information matrix is
$$
J_n^*
=
C_n^*-B_n^*(A_n^*)^{-1}(B_n^*)^\top.
$$

Let $J_n$ denote the corresponding matrix
constructed from the estimated adjustment
space. Write $\mathcal S=\operatorname{supp}(\beta^*)$
and $s=|\mathcal S|$.
The oracle regularity conditions require
well-conditioned nuisance and active profiled
information blocks, together with the
irrepresentability condition
$$
\left\|
J_{n,\mathcal S^c\mathcal S}^*
(J_{n,\mathcal S\mathcal S}^*)^{-1}
\right\|_\infty
\leq1-2\mu
$$
with probability tending to one, for some
fixed $0<\mu<1/2$.

Exact residualization implies that the
estimated and oracle designs share the same
risk-set weights at their respective true
parameters. This property allows the
adjustment-space perturbation bounds in
Proposition~\ref{prop:main_adjustment_space}
to be propagated through the Cox information
matrix.

In particular, define
$
\varepsilon_{H,n}
=
C_{\pi,n}(1+M_X)^2(h_n+h_n^2),
$
where $C_{\pi,n}/n$ bounds the maximum true
risk-set weight at observed failure times.
Under the regularity conditions in the
Supplementary Material, if
$r\varepsilon_{H,n}\longrightarrow0$
and
$s\varepsilon_{H,n}\longrightarrow0$,
then
$$
\|J_n-J_n^*\|_{\max}
=
O_P(\varepsilon_{H,n}).
$$

Consequently, the active profiled information
remains well conditioned and the estimated
design satisfies
$$
\left\|
J_{n,\mathcal S^c\mathcal S}
(J_{n,\mathcal S\mathcal S})^{-1}
\right\|_\infty
\leq1-\mu
$$
with probability tending to one.

\subsection{Estimation and Variable-Selection Consistency}
\label{subsec:theory_selection}

The sparsity tuning parameter is determined
by the Cox score after accounting for the
unpenalized adjustment-score coefficients.
Let $U_{\alpha,n}$ and $U_{\beta,n}$
denote the nuisance and covariate score
blocks at the true transformed parameter,
and let $A_n$ and $B_n$ denote the
corresponding Hessian blocks. Define
$
V_n
=
U_{\beta,n}-B_nA_n^{-1}U_{\alpha,n}.
$
The martingale concentration and information
perturbation results in the Supplementary
Material establish that
$$
P\left\{
\|V_n\|_\infty
\leq C_0\omega_n^{\mathrm{br}}
\right\}
\longrightarrow1
$$
for a fixed constant $C_0<\infty$.
The rate $\omega_n^{\mathrm{br}}$,
specified in the Supplementary Material,
accounts for both score blocks and the
estimation of the adjustment space.

\begin{theorem}[Estimation and variable selection]
	\label{thm:main_selection}
	
	Suppose that the first-stage accuracy,
	threshold, restricted-design, Cox regularity,
	and local-remainder conditions specified above
	and in the Supplementary Material hold. Assume
	also that
	$r\varepsilon_{H,n}\longrightarrow0$
	and
	$s\varepsilon_{H,n}\longrightarrow0$.
	
	Choose
	$\lambda_1=C_\lambda\omega_n^{\mathrm{br}},$
	where $C_\lambda$ is a sufficiently large
	fixed constant relative to the score bound
	and the irrepresentability margin.
	
	Then, with probability tending to one, the
	LVGGM-Cox optimization problem with the
	effective score basis admits a unique finite
	global minimizer. The coefficient estimator
	satisfies
	$$
	\|\widehat\beta-\beta^*\|_\infty
	=O_P(\lambda_1),
	\qquad
	\|\widehat\beta-\beta^*\|_2
	=O_P(\sqrt{s}\lambda_1),
	\qquad
	\|\widehat\beta-\beta^*\|_1
	=O_P(s\lambda_1).
	$$
	Furthermore,
	$$
	P\!\left\{
	\operatorname{supp}(\widehat\beta)
	\subseteq\mathcal S
	\right\}
	\longrightarrow1.
	$$
	If the minimum signal strength
	$
	\beta_{\min}
	:=
	\min_{j\in\mathcal S}|\beta_j^*|
	$
	satisfies
	$\beta_{\min}/\lambda_1\longrightarrow\infty$,
	then	
	$$
	P\!\left\{
	\operatorname{sign}(\widehat\beta)
	=
	\operatorname{sign}(\beta^*)
	\right\}
	\longrightarrow1.
	$$
	
\end{theorem}

Theorem~\ref{thm:main_selection} establishes
estimation error bounds for the original
sparse Cox coefficients while accounting
for the estimated adjustment space.
The support-inclusion result rules out
false positives asymptotically, while the
minimum-signal condition ensures recovery
of all active coefficients with their
correct signs.

\section{Simulation studies}
\label{sec:simulation}

\subsection{Monte Carlo design}

We compare LVGGM-Cox with Cox--Lasso and
FarmHazard-L \citep{bayle2022factor} across
five dependence structures designed to
examine different aspects of variable
selection.

We additionally include LVGGM-Cox+Graph,
described in Supplementary
Section~\ref{sec:graph_extension},
to assess whether network regularization
provides incremental benefits beyond
precision-based adjustment.

Scenarios A and B are generated from
sparse-minus-low-rank precision models and
examine variable selection under localized
conditional dependence. Scenario A considers
dispersed active covariates, whereas Scenario B
concentrates the active covariates within a
densely connected group with similar positive
effects. These settings examine the role of
the conditional-dependence structure in
adjustment-space construction.

Scenarios C and D examine conventional
factor-driven dependence using multifactor
and equicorrelated covariance models,
respectively, following the general structures
considered by \citet{bayle2022factor}.
Scenario E provides an independent-covariate
benchmark.

We use a training sample size of 200,
dimensions of 200 and 300, and six active
covariates. Each scenario--dimension
configuration is replicated 500 times.

Tuning parameters are selected by five-fold sparse
generalized cross-validation \citep{bradic2011regularization}
at each applicable stage. For the LVGGM, the two penalty parameters are searched over a grid with five equally spaced values for one parameter and ten for the other, with the allocation varying by scenario. At the Cox stage, each applicable penalty parameter has ten candidate values.
Candidate ranges are chosen through pilot runs to
ensure that the selected tuning parameters lie
in the interior of the search grids.

\subsection{Simulation Settings}
\label{sec:simulation-settings}

In each scenario, the covariance matrix is standardized
to have unit diagonal before generating
$X_i\overset{\mathrm{iid}}{\sim}N_p(0,\Sigma)$.
All regression coefficients refer to these standardized
covariates. Write the active set as $\mathcal S=\{j_1<\cdots<j_6\}$, with $\beta_j^*=0$ for $j\notin\mathcal S$.

For Scenarios A and B, the raw covariance is constructed
from a sparse-minus-low-rank precision model with three
latent factors as
$\Sigma_{\mathrm{raw}}=(S_{\mathrm{raw}}-L_{\mathrm{raw}})^{-1}$, where $S_{\mathrm{raw}}=0.50I_p+\mathcal L(E,w)$ and
$L_{\mathrm{raw}}=0.50\,\lambda_{\min}(S_{\mathrm{raw}})\frac{HH^\top}{\lambda_{\max}(HH^\top)}$. Here, $H\in\mathbb R^{p\times3}$ has entries $H_{jk}\overset{\mathrm{iid}}{\sim}N(0,1)$, and
$\mathcal L(E,w)$ is the weighted graph Laplacian,
with off-diagonal entries equal to negative edge weights
and diagonal entries equal to sums of incident weights.
The scenario-specific constructions are as follows.

\begin{enumerate}
	
	\item[\textnormal{(A)}]
	\textbf{Dispersed active covariates.}
	A ring is augmented with randomly selected unconnected
	pairs until the average degree reaches six, with
	independent weights $w_{jk}\sim\operatorname{Unif}(0.20,0.30)$.
	Six active nodes are selected greedily in a random
	order, excluding neighbors of previously selected nodes;
	selection stops at six and restarts with a new ordering
	if necessary. The coefficients are $\beta_{j_\ell}^*=(-1)^{\ell+1}M_\ell$,
	where $M_\ell\overset{\mathrm{iid}}{\sim}
	\operatorname{Unif}(0.80,1.20)$.
	
	\item[\textnormal{(B)}]
	\textbf{Clustered active covariates.}
	Six active indices are sampled uniformly without replacement, and all pairs of corresponding nodes are connected. Inactive indices are randomly ordered on a circle and connected at circular distances one, seven, and thirteen; two distinct active nodes are each connected to a distinct inactive node. Within-active and background edge weights are generated independently from $\operatorname{Unif}(0.50,0.65)$
	and $\operatorname{Unif}(0.20,0.30)$, respectively,
	while active--inactive edge weights are fixed at 0.01.
	The active coefficients satisfy
	$\beta_{j_\ell}^*\overset{\mathrm{iid}}{\sim}\operatorname{Unif}(0.95,1.05)$.

	\item[\textnormal{(C)}]
	\textbf{Factor covariance.}
	With three latent factors, construct
	$\Sigma_{\mathrm{raw}}=B_{\mathrm{raw}}B_{\mathrm{raw}}^\top+2I_p$, where $B_{\mathrm{raw}}\in\mathbb R^{p\times3}$
	has entries $(B_{\mathrm{raw}})_{jk}\overset{\mathrm{iid}}{\sim}N(0,0.80^2)$. The six active positions are 
	$j_\ell=\operatorname{round}\{0.10p+0.80p(\ell-1)/5\}$,
	for $\ell=1,\ldots,6$, with $\beta_{j_\ell}^*=(-1)^{\ell+1}M_\ell$
	and $M_\ell\overset{\mathrm{iid}}{\sim}\operatorname{Unif}(1.80,2.20)$.

	\item[\textnormal{(D)}]
	\textbf{Equicorrelated one-factor covariance.}
	Set $\Sigma_{\mathrm{raw}}=(1-\rho)I_p+\rho1_p1_p^\top$
	with $\rho=0.40$. Six active indices are sampled uniformly without replacement, with $\beta_{j_\ell}^*\overset{\mathrm{iid}}{\sim}\operatorname{Unif}(1.80,2.20)$.
	
	\item[\textnormal{(E)}]
	\textbf{Independent-covariate benchmark.}
	Set $\Sigma_{\mathrm{raw}}=I_p$ and sample six active indices uniformly without replacement.
	The coefficients are $\beta_{j_\ell}^*=Z_\ell M_\ell$,
	where $Z\sim\operatorname{Unif}\left\{z\in\{-1,1\}^{6}:\sum_{\ell=1}^{6}z_\ell=0\right\}$
	and $M_\ell\overset{\mathrm{iid}}{\sim}\operatorname{Unif}(1.80,2.20)$.
	The active set, sign assignment, and coefficient magnitudes
	are generated independently.

\end{enumerate}

At each Monte Carlo repetition, population covariance
matrices are regenerated in Scenarios A--C and remain
fixed in Scenarios D--E. Active sets are resampled
except in Scenario C, and nonzero coefficients are
regenerated in all scenarios. Training and test samples
within each repetition share the same population
covariance matrix and coefficient vector.

\subsection{Survival and censoring model}

Let the covariate vector for subject $i$ and the true
regression coefficient vector for the current population
be denoted by
$X_i\in\mathbb R^p$ and $\beta^*\in\mathbb R^p,$
respectively. Conditional on the covariates, the event
time follows an exponential proportional hazards model:
$
T_i\mid X_i
\sim
\operatorname{Exp}(\lambda_i)
$
and
$
\lambda_i
=
\lambda_0
\exp\left( X_i^\top\beta^*\right),
$
with
$\lambda_0=0.10$.
Censoring times are generated independently from an
exponential distribution with a common rate within
each training or test sample:
$
C_i\sim\operatorname{Exp}(\lambda_C).
$
For each sample, its censoring rate is
calibrated using the event rates computed from its
generated covariates:
$
\frac{1}{m}\sum_{i=1}^{m}
\frac{\lambda_C}{\lambda_C+\lambda_i}
=0.3,
$
where $m$ is the size of that sample. The realized censoring proportion fluctuates around 30%.

\subsection{Performance measures}

Variable-selection performance is assessed by the true
positive rate (TPR), false discovery rate (FDR), exact
support recovery, and the number of selected variables.
Coefficients with absolute values exceeding 0.01 are
considered nonzero. TPR is the proportion of active
variables selected, whereas FDR is the proportion of
selected variables that are inactive, defined as zero
when none are selected. Exact support recovery indicates
whether the selected set equals the true active set.
Predictive discrimination is assessed by Harrell's
C-index on an independent test sample of size 300
generated from the same population as the training sample.
All measures are averaged over 500 repetitions for each
method and scenario--dimension configuration.

\subsection{Simulation Results}

Tables~\ref{tab:sim-A}, \ref{tab:sim-B}, \ref{tab:sim-C},
\ref{tab:sim-D}, and~\ref{tab:sim-E} summarize the performance
of the four methods across Scenarios A--E. We place particular emphasis on exact support recovery because it requires
simultaneous identification of all active
covariates and exclusion of all inactive
covariates.

\begin{figure}[htbp]
	\centering
	\begin{minipage}{0.49\textwidth}
		\centering
		\includegraphics[width=\linewidth]{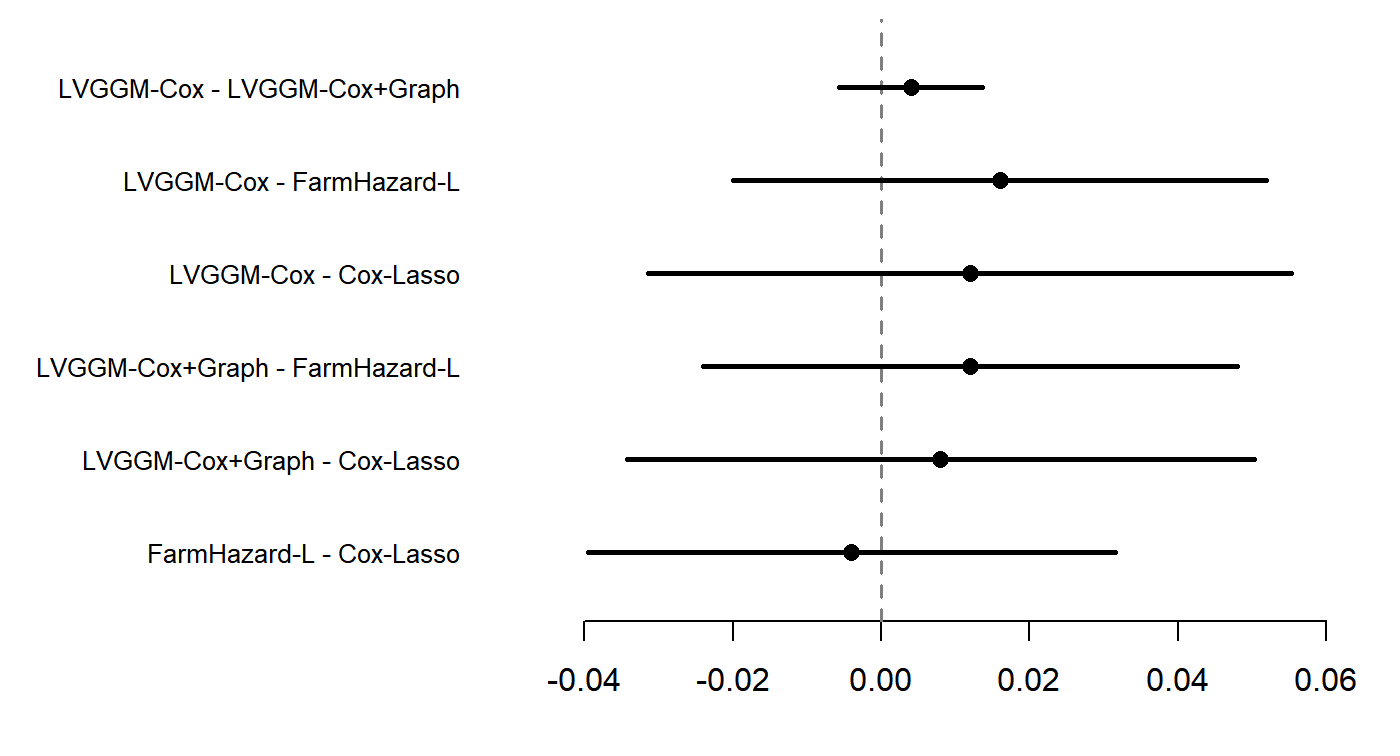}
		\par\small (a) $p=200$
	\end{minipage}\hfill
	\begin{minipage}{0.49\textwidth}
		\centering
		\includegraphics[width=\linewidth]{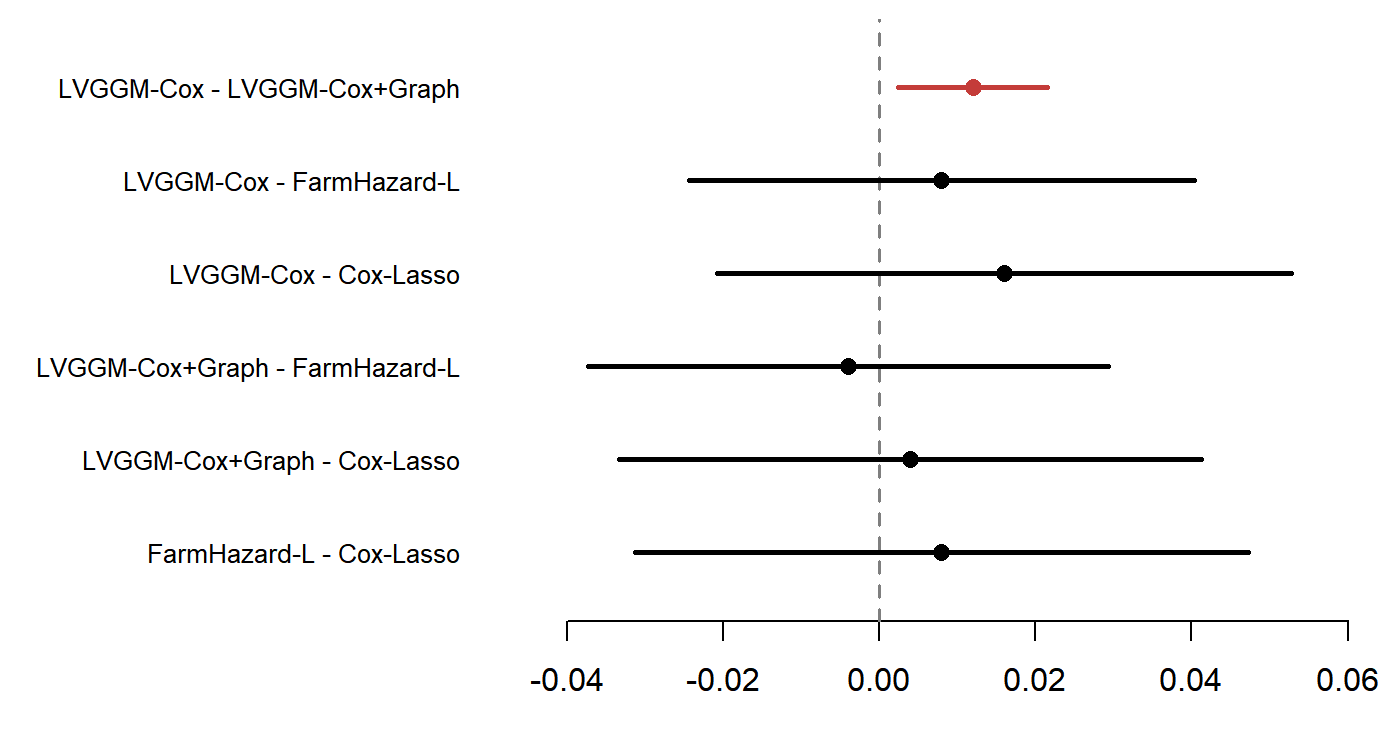}
		\par\small (b) $p=300$
	\end{minipage}
	\caption{Pairwise comparisons of methods for the Exact metric in Scenario A.}
	\label{fig:exact-A}
	\begin{minipage}{0.49\textwidth}
		\centering
		\includegraphics[width=\linewidth]{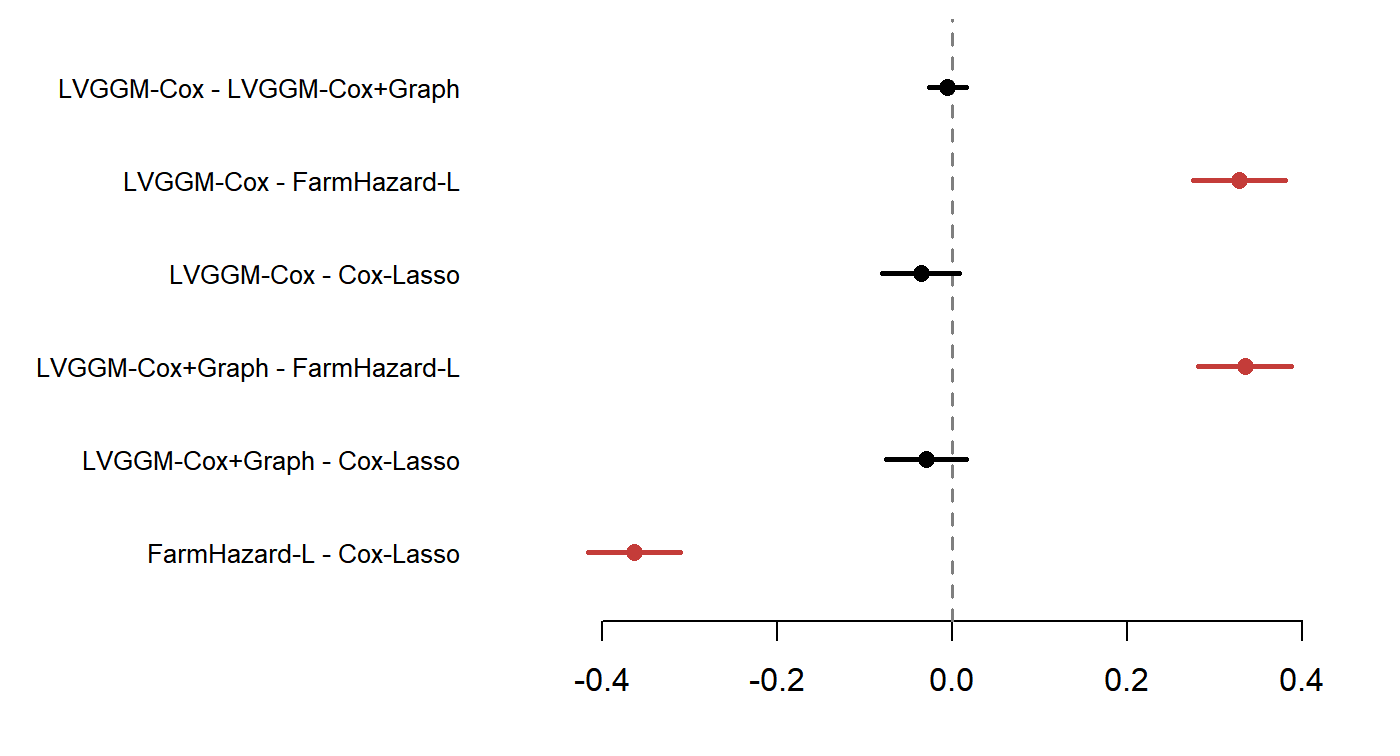}
		\par\small (a) $p=200$
	\end{minipage}\hfill
	\begin{minipage}{0.49\textwidth}
		\centering
		\includegraphics[width=\linewidth]{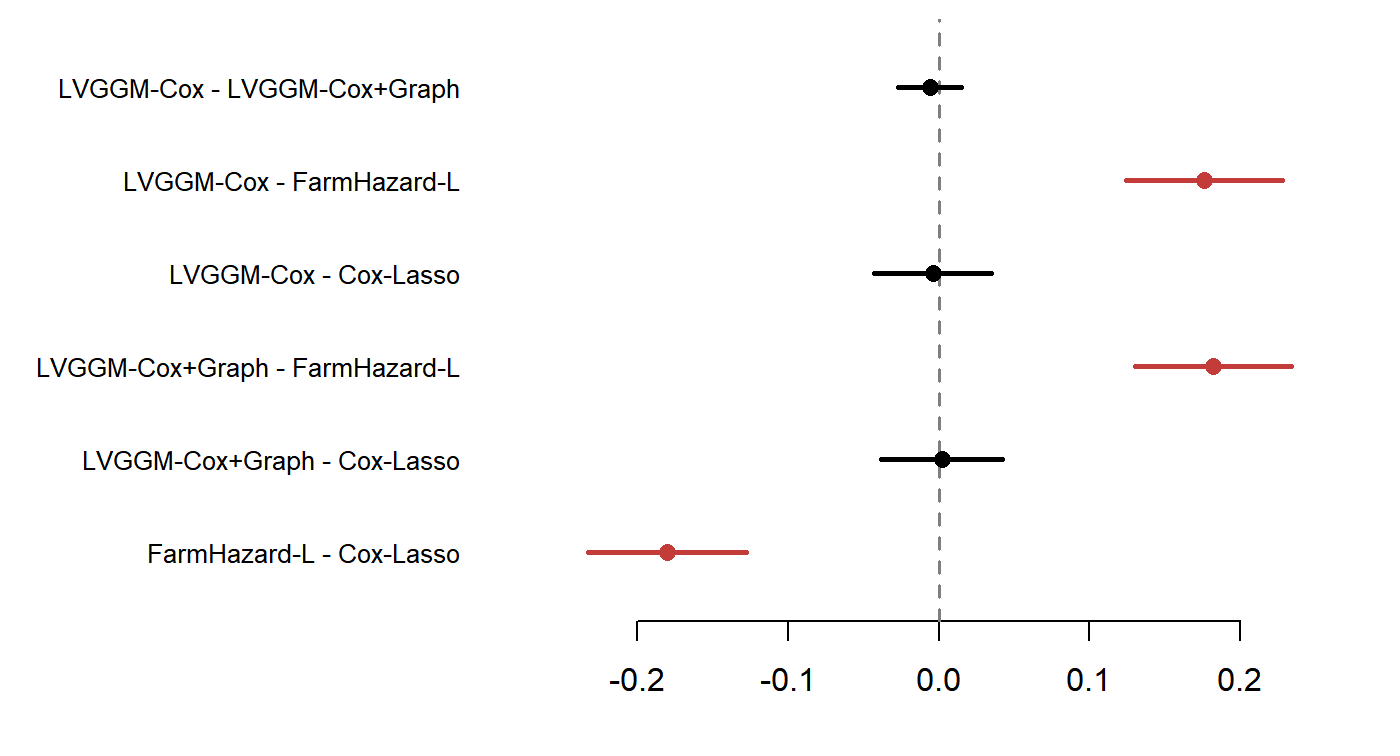}
		\par\small (b) $p=300$
	\end{minipage}
	\caption{Pairwise comparisons of methods for the Exact metric in Scenario B.}
	\label{fig:exact-B}
	
	\par\vspace{1em}
	
	\begin{minipage}{0.49\textwidth}
		\centering
		\includegraphics[width=\linewidth]{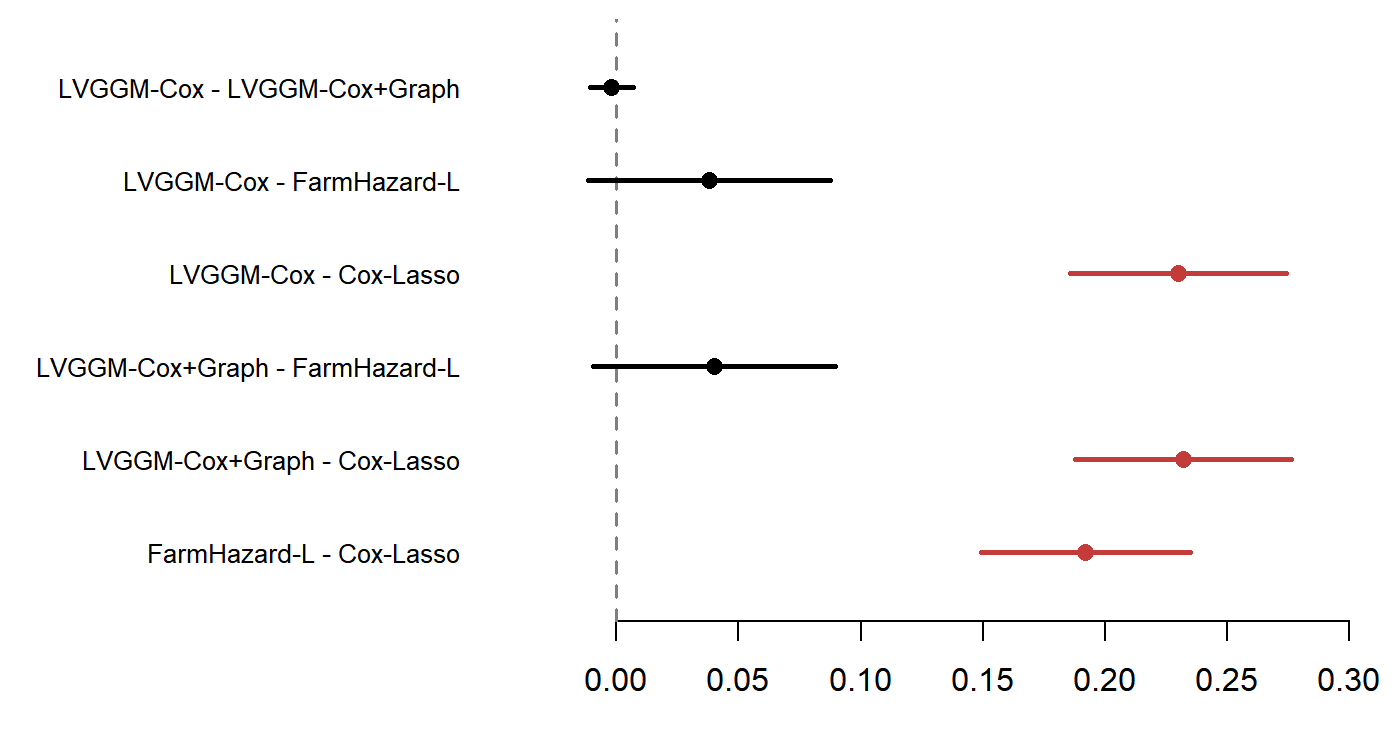}
		\par\small (a) $p=200$
	\end{minipage}\hfill
	\begin{minipage}{0.49\textwidth}
		\centering
		\includegraphics[width=\linewidth]{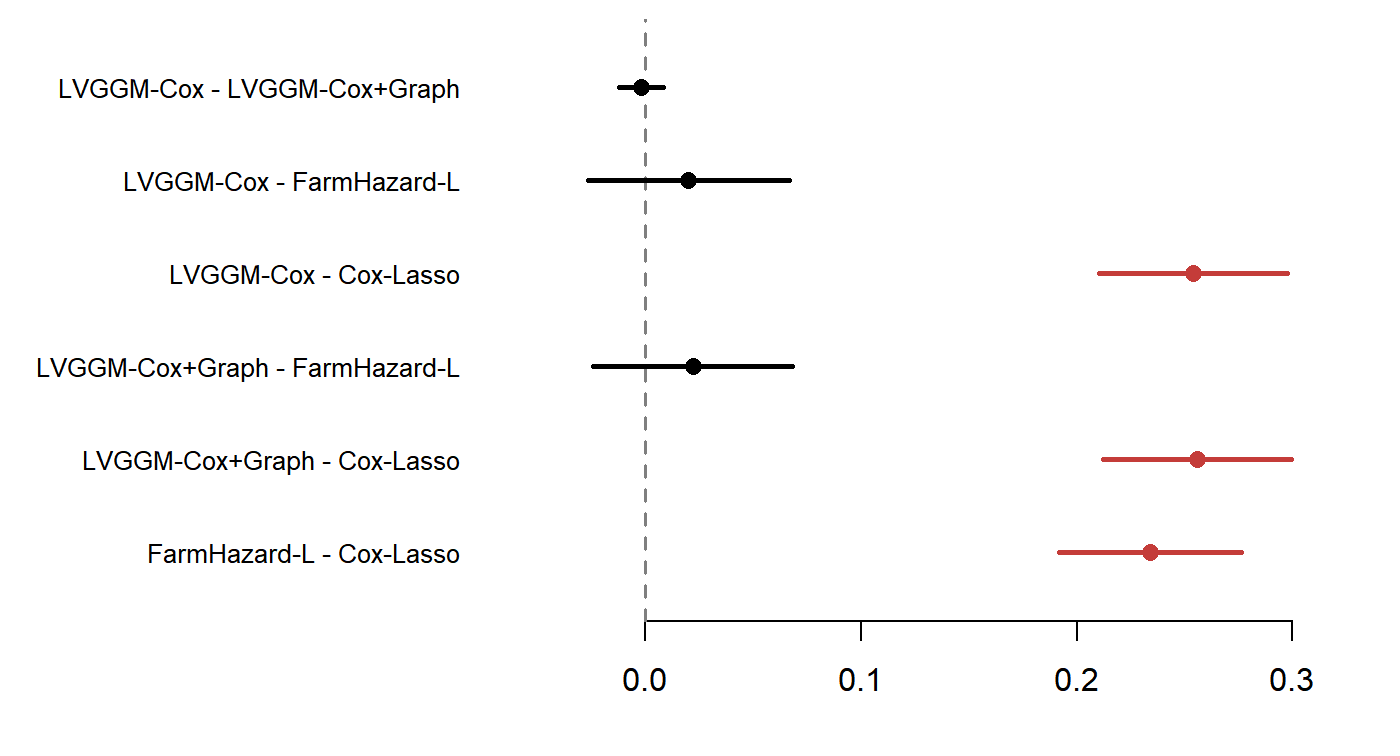}
		\par\small (b) $p=300$
	\end{minipage}
	\caption{Pairwise comparisons of methods for the Exact metric in Scenario C.}
	\label{fig:exact-C}
	
	\par\vspace{1em}

\end{figure}

\begin{figure}[htbp]
	\centering
	\begin{minipage}{0.49\textwidth}
		\centering
		\includegraphics[width=\linewidth]{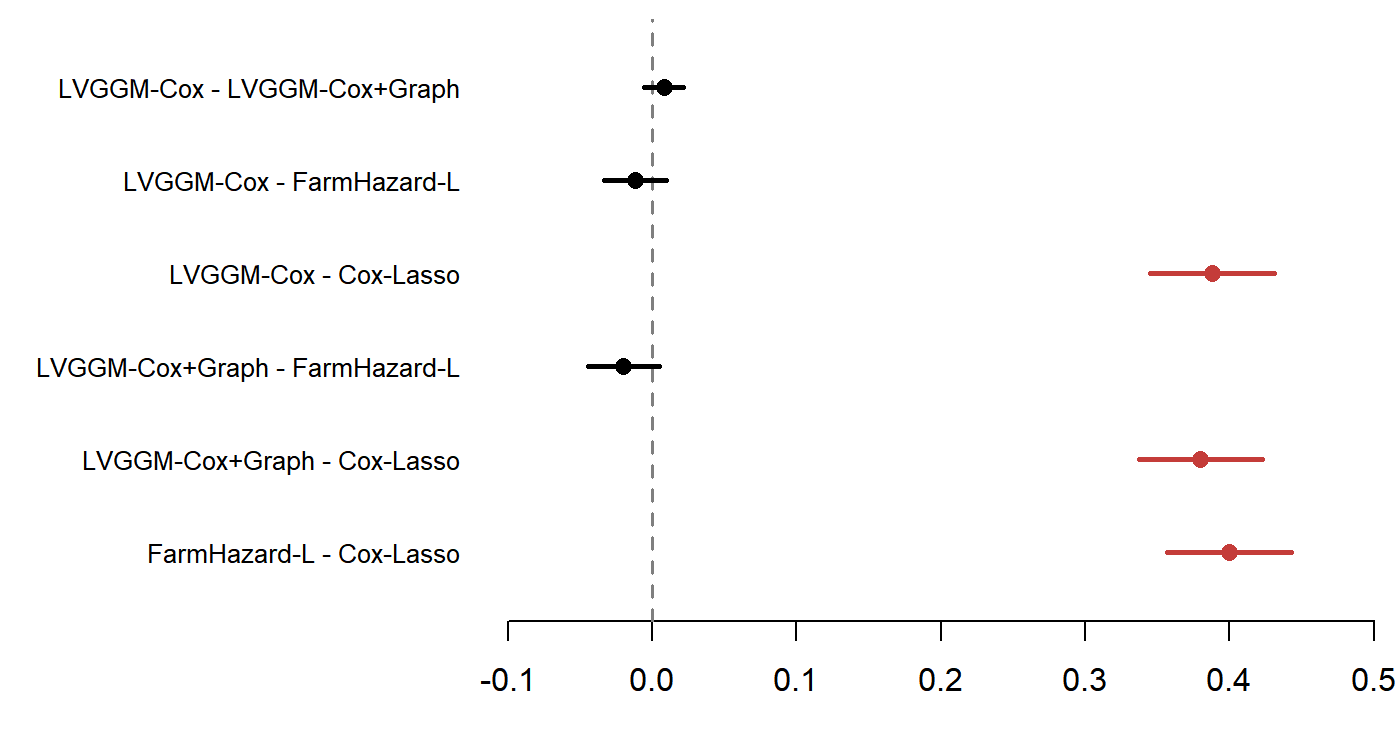}
		\par\small (a) $p=200$
	\end{minipage}\hfill
	\begin{minipage}{0.49\textwidth}
		\centering
		\includegraphics[width=\linewidth]{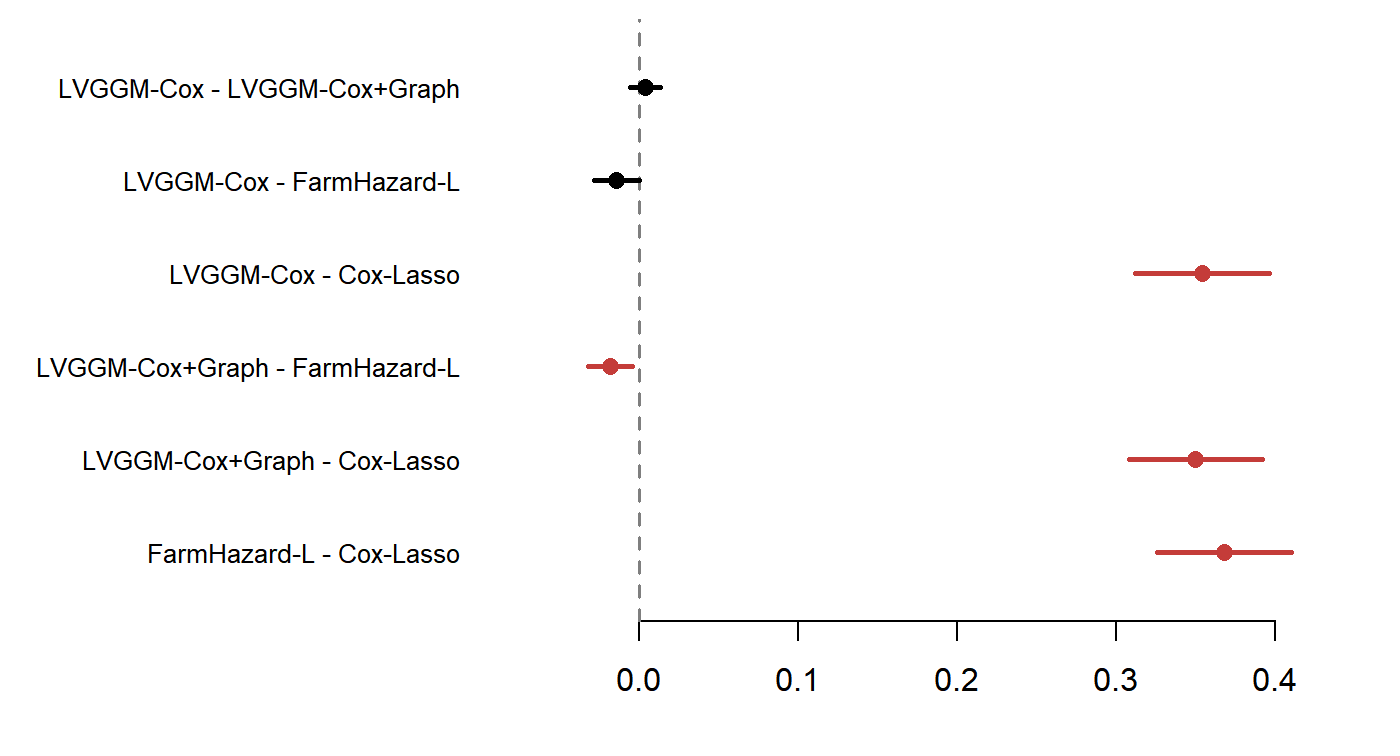}
		\par\small (b) $p=300$
	\end{minipage}
	\caption{Pairwise comparisons of methods for the Exact metric in Scenario D.}
	\label{fig:exact-D}
	
	\par\vspace{1em}
	
	\begin{minipage}{0.49\textwidth}
		\centering
		\includegraphics[width=\linewidth]{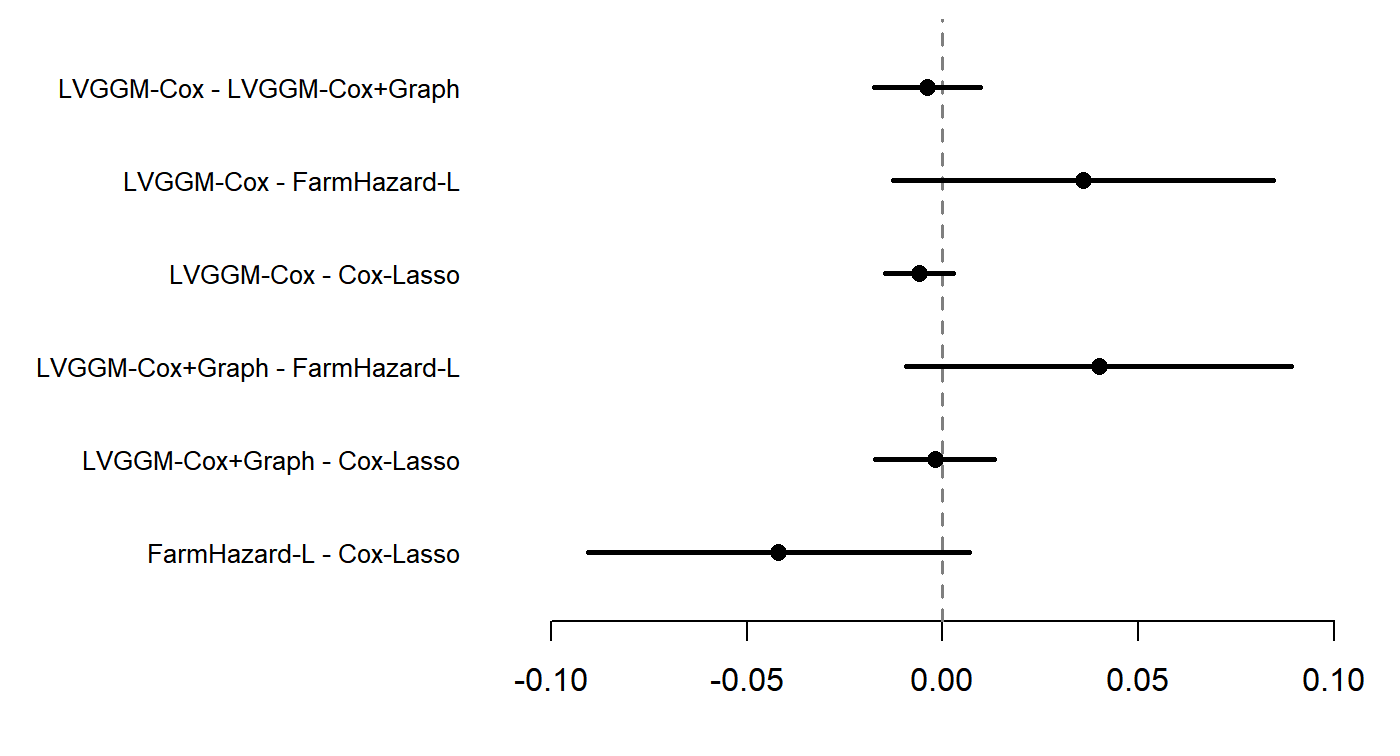}
		\par\small (a) $p=200$
	\end{minipage}\hfill
	\begin{minipage}{0.49\textwidth}
		\centering
		\includegraphics[width=\linewidth]{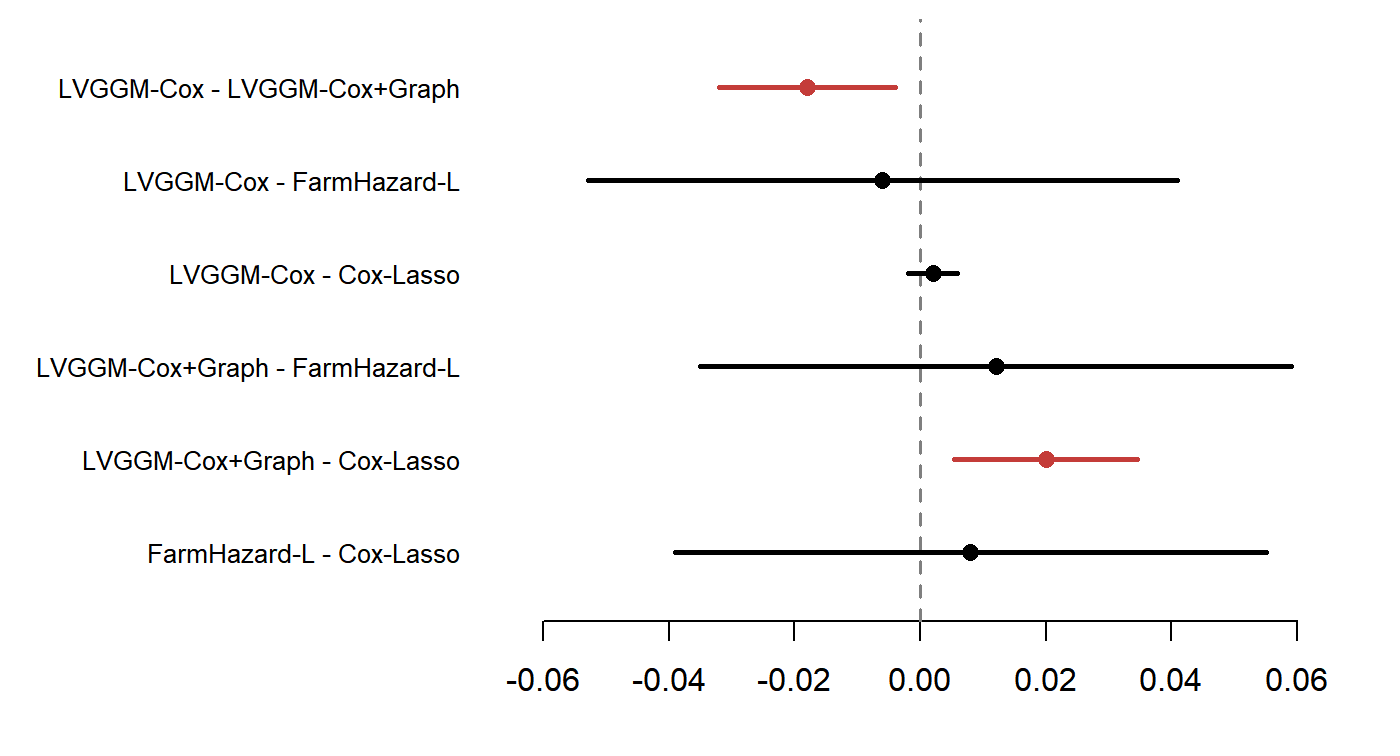}
		\par\small (b) $p=300$
	\end{minipage}
	\caption{Pairwise comparisons of methods for the Exact metric in Scenario E.}
	\label{fig:exact-E}
\end{figure}

Figures~\ref{fig:exact-A}, \ref{fig:exact-B},
\ref{fig:exact-C}, \ref{fig:exact-D}, and~\ref{fig:exact-E}
, report mean paired
differences in exact support recovery with
pointwise 95\% confidence intervals.
Within each repetition, the paired difference
is the first method's exact-recovery indicator
minus the second's. Confidence intervals are
constructed using the mean paired difference
plus or minus 1.96 estimated standard errors.

Positive differences favor the first method,
and negative differences favor the second.
Intervals excluding zero are displayed in red,
and those including zero are displayed in black.

In Scenario A, with dispersed active covariates,
the four methods achieve similar selection
performance (Table~\ref{tab:sim-A}).
Exact support recovery rates range from
0.502 to 0.518 at dimension 200 and from
0.546 to 0.562 at dimension 300.
The difference between LVGGM-Cox and
LVGGM-Cox+Graph at dimension 300 is
0.012 in favor of LVGGM-Cox
(Figure~\ref{fig:exact-A}).

Scenario B provides the clearest distinction
between precision- and covariance-based
adjustment. With active covariates concentrated
within a densely connected conditional-dependence
group, LVGGM-Cox achieves higher TPR, lower FDR,
and higher exact support recovery than
FarmHazard-L at both dimensions
(Table~\ref{tab:sim-B}).
The paired confidence intervals for the
exact-recovery differences between FarmHazard-L
and each of the other three methods exclude
zero at both dimensions
(Figure~\ref{fig:exact-B}).

LVGGM-Cox performs comparably to Cox--Lasso
in this setting, and the graph-regularized
extension produces similar selection results.
FarmHazard-L also has the lowest mean C-index
among the four methods.

The results are consistent with the structural
analysis in Section~\ref{sec:motivation}.
The densely connected active covariates have
similar positive coefficients, aligning the
true signal with their group-average direction.
Such a direction can contribute prominently
to the marginal covariance structure through
localized conditional dependence.
Precision-based adjustment explicitly models
this dependence separately from the low-rank
latent component, providing a distinct basis
for constructing the adjustment space.

In Scenarios C and D, LVGGM-Cox retains the
variable-selection benefits of conventional
factor adjustment. Both LVGGM-informed
estimators achieve broadly similar selection
performance to FarmHazard-L
(Tables~\ref{tab:sim-C} and~\ref{tab:sim-D}).
Most corresponding paired confidence intervals
for exact support recovery include zero.
The exception is a small advantage for
FarmHazard-L over LVGGM-Cox+Graph in Scenario D
at dimension 300
(Figures~\ref{fig:exact-C} and~\ref{fig:exact-D}).

The improvements over Cox--Lasso are substantial.
In Scenario C, the exact support recovery rates
of Cox--Lasso are 0.064 and 0.052 at dimensions
200 and 300, respectively, compared with
rates between 0.256 and 0.308 for the three
adjusted methods. In Scenario D, Cox--Lasso
achieves no exact recovery in 500 repetitions
at either dimension, whereas the adjusted
methods achieve recovery rates between
0.350 and 0.400. The adjusted methods also
substantially reduce false discoveries and
select smaller models. The corresponding
paired confidence intervals exclude zero
(Figures~\ref{fig:exact-C} and~\ref{fig:exact-D}).

These results complement the covariance--precision
relationship established in
Section~\ref{sec:motivation}.
In particular, the equicorrelated covariance
model in Scenario D admits a one-factor
representation with spherical idiosyncratic
covariance. Under this representation, the
population precision-derived and leading
covariance loading spaces coincide.
The results illustrate how precision-based
adjustment preserves the selection advantages
of conventional factor adjustment under
factor-driven dependence.

In the independent-covariate benchmark of Scenario E,
the four methods again perform similarly
(Table~\ref{tab:sim-E}). At dimension 300, two
pairwise exact-recovery intervals exclude zero, but
their corresponding mean differences are only -0.018
and 0.020 (Figure~\ref{fig:exact-E}).

Across the five scenarios, LVGGM-Cox combines
the complementary strengths of Cox--Lasso
and conventional factor adjustment.
It achieves selection performance comparable
to Cox--Lasso in the sparse-precision settings,
while retaining the substantial reductions
in false discoveries provided by factor
adjustment under shared latent variation.
The similar performance in the independent
setting further demonstrates the adaptability
of precision-derived adjustment across the
dependence structures considered.

The graph-regularized extension yields
selection performance broadly similar to
that of LVGGM-Cox across the simulated
settings. Thus, the observed improvements
over Cox--Lasso in the factor-driven settings
are achieved without requiring additional
network regularization.

These results suggest that modeling
covariate dependence for adjustment and
imposing network smoothness on regression
coefficients serve distinct purposes.
In the settings considered, the latter
provides no consistent incremental benefit.

\section{Real data analysis}
\label{sec:real_data}

The Molecular Taxonomy of Breast Cancer International Consortium
(METABRIC) dataset comprises molecular profiles and clinical
follow-up data from patients with breast cancer. Gene-expression and overall survival data are available from cBioPortal for Cancer Genomics (study identifier: \texttt{brca\_metabric}). The original METABRIC study and a subsequent genomic analysis are described in
\citet{curtis2012genomic} and \citet{pereira2016somatic},
respectively.

Expression samples were linked to patients using sample and
patient identifiers, whose uniqueness and correspondence
were verified. The data contained 1,980 expression samples,
one per matched patient. Overall survival time was recorded
in months; death was the event, and living patients were
right-censored at their recorded survival time. Patients
with missing, non-finite, or non-positive survival times
or invalid survival status were excluded. One patient had
a recorded survival time of zero months, leaving 1,979
patients with eligible survival data. Of the original 20,603 expression rows, we retained only those whose Entrez Gene ID occurred exactly once. All rows with duplicated IDs were discarded rather than selecting a representative row, leaving 19,812 gene-expression features. Among the 1,979 patients with eligible survival data, 16
had at least one non-finite expression value and were
excluded. The final complete-case dataset comprised 1,963
patients (1,137 deaths and 826 right-censored observations)
and 19,812 gene-expression features. No expression values
were imputed at this stage.

For the real-data analysis, we compare LVGGM-Cox without
graph regularization with FarmHazard-L and Cox--Lasso. For
each Cox model, the penalty parameter is selected by
five-fold cross-validation within the training set from
a grid of 20 equally spaced candidate values. Because the
number of useful factor-adjustment directions is unknown
and retaining too many may introduce unstable adjustment
scores, we select the eigenvalue threshold $\tau_L$ based
on held-out predictive performance.

Within each training set, we fit a marginal Cox model for
each gene and rank genes by the absolute estimated coefficient
divided by its standard error, following
\cite{zhao2012principled}. A preliminary diagnostic using
all 1,963 patients indicated redundancy among highly ranked
genes: under an absolute Pearson correlation cap of 0.6,
70 of the original top 200 would not be retained. For
screening, we proceed down the ranking and retain a gene
only if its absolute Pearson correlation with every
previously retained gene is at most 0.6, stopping when 200
genes have been selected. Ranking and correlations use
unstandardized training-set expression values. The selected
genes are then standardized using training-set means and
standard deviations, which are also applied to the test set.

We select the LVGGM-Cox eigenvalue threshold
from 10 candidates using the mean validation
C-index over 50 preliminary training--validation
splits stratified by survival event status.
Each split assigns 600 patients to training
and 300 to validation, with the remaining
patients unused.

With the selected threshold fixed, we compare
the three methods over 200 additional
training--test splits using the same sample
sizes and stratification. The methods share
the same split within each repetition.
Within each comparison split, gene screening,
standardization, model estimation, and Cox
penalty tuning are performed using the training
data. Predictive discrimination is evaluated
on the corresponding test set and summarized
by the mean C-index over the 200 comparison
splits.

For the full-data fits, we repeat screening,
standardization, tuning, and fitting using all 1,963
patients. Screening uses unstandardized expression values;
the 200 selected genes are then standardized using the full sample. The selected eigenvalue threshold is used for LVGGM-Cox. Reported
coefficients and the absolute selection threshold of 0.01
refer to standardized expression values.

\begin{figure}[htbp]
	\centering
	\includegraphics[width=\textwidth]{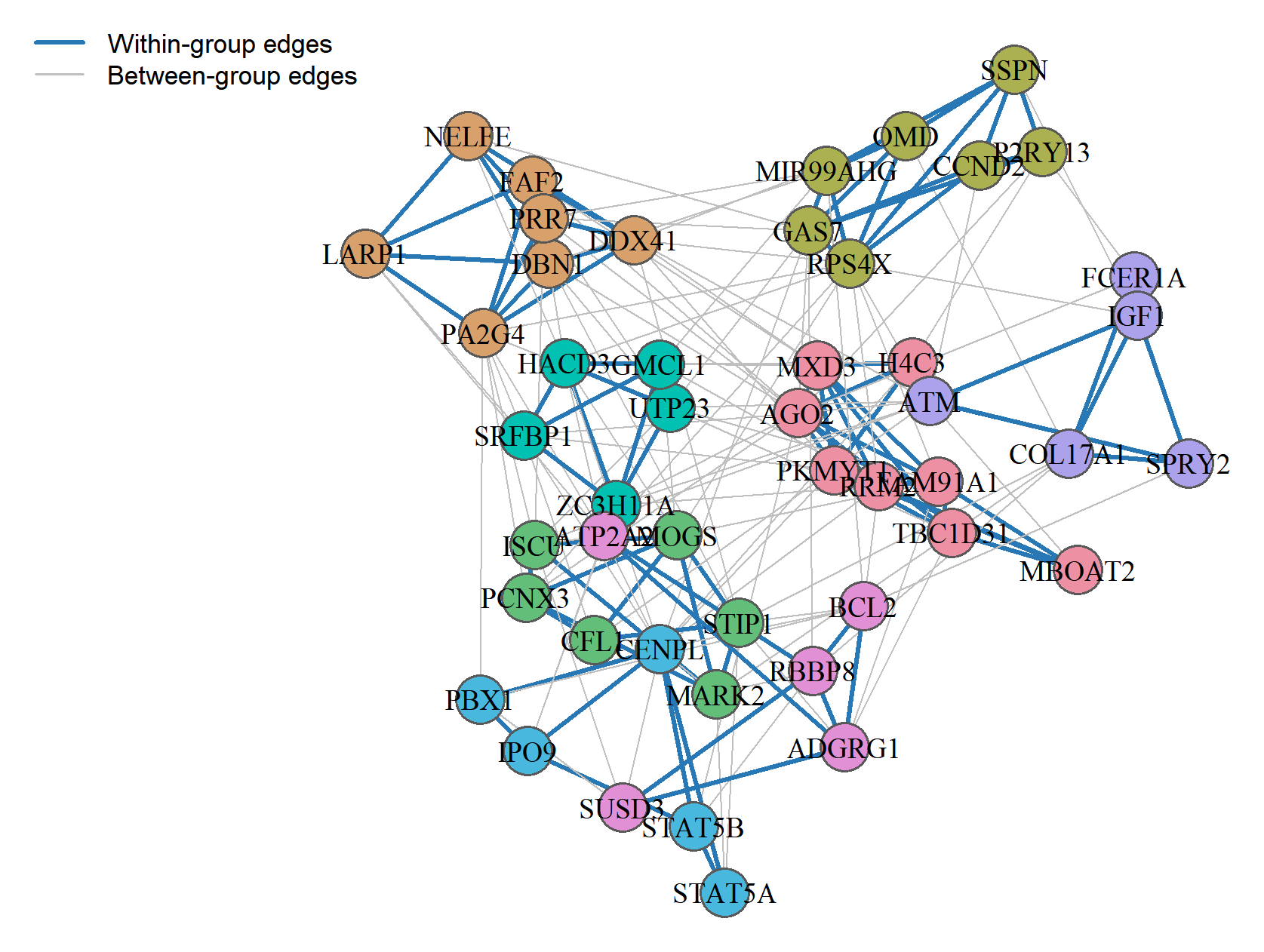}
	\caption{Gene clusters in the estimated precision network of the screened genes.}
	\label{fig:gene_network_groups}
	
	\par\vspace{1em}
	
	\centering
	\includegraphics[width=0.80\textwidth]{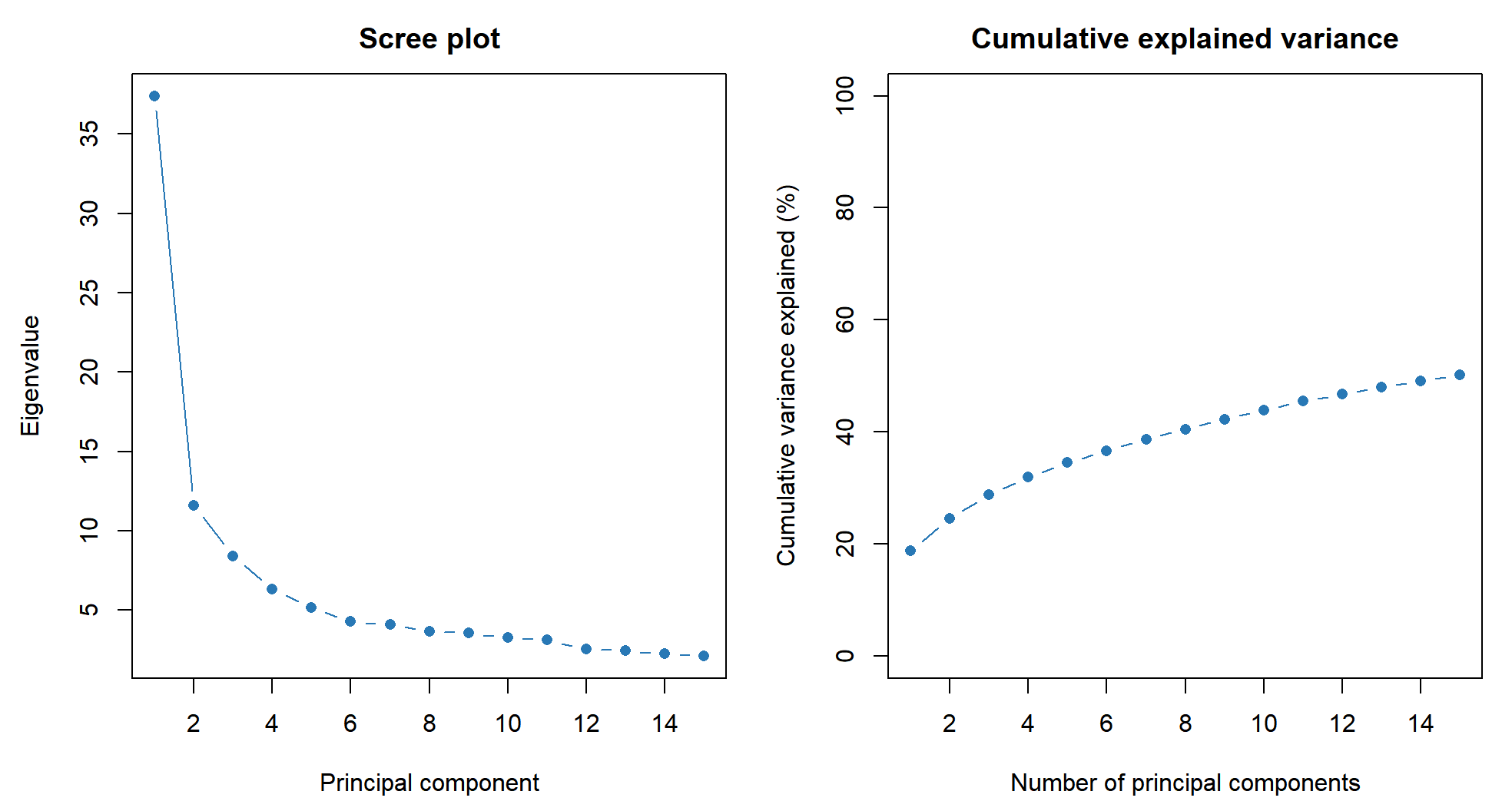}
	\caption{Principal component analysis of the standardized screened gene features.}
	\label{fig:gene_pca}
\end{figure}

To characterize the dependence structure encountered after correlation-capped screening, we examined the 200 genes selected in one illustrative training split. We formed an empirical precision network by inverting the sample covariance matrix of these genes and retaining edges whose absolute precision-matrix entries were at least 0.30. We then identified densely connected candidate groups and selected eight non-overlapping representative groups for display. These groups comprise 48 genes (Figure~\ref{fig:gene_network_groups}); the remaining screened genes are not shown.

The estimated precision network reveals gene clusters
among the screened genes, despite the restriction
on pairwise marginal correlations. At the same time, the principal component analysis in Figure~\ref{fig:gene_pca}
reveals substantial shared variation.
The first principal component explains
approximately 19\% of the total variance,
and the first 15 components together explain
approximately half.

The coexistence of shared variation and
localized conditional associations provides
an empirical motivation for distinguishing
these sources of dependence when constructing
an adjustment space. These features also
connect the METABRIC application to the
localized-dependence and factor-covariance
settings examined in the simulation study.
The displayed network is constructed from
the empirical marginal precision matrix,
whereas LVGGM-Cox further decomposes the
precision structure into sparse and low-rank
components.

Table~\ref{tab:out_of_sample_cindex} reports
similar mean held-out C-indices across the
three methods, with LVGGM-Cox attaining the
largest numerical mean. The full-data fits
show a more pronounced difference in model
size. At the prespecified absolute coefficient
threshold of 0.01, LVGGM-Cox selected 27 genes,
compared with 38 for FarmHazard-L and 45 for
Cox--Lasso. These represent reductions of
approximately 29\% and 40\%, respectively.

Sixteen genes were selected by all three
methods. Among genes selected by more than
one method, the estimated coefficients had
consistent signs across the selecting methods
(Table~\ref{tab:selected_genes_all}).

The METABRIC results highlight the potential
of precision-based adjustment to obtain more
compact gene signatures while maintaining
comparable predictive discrimination.

\section{Discussion}
\label{sec:discussion}

The choice of adjustment space is central to
variable selection with dependent covariates.
Shared latent variation can make inactive
variables difficult to distinguish from active
ones, whereas localized conditional dependence
can generate dominant covariance directions
that are informative about individual effects.
These two mechanisms motivate an adjustment
strategy that accounts for the structural
origin of covariate dependence.

We developed LVGGM-Cox by connecting a
sparse-minus-low-rank precision decomposition
with factor-adjusted Cox regression.
The Woodbury representation characterizes
how latent variation and conditional
associations jointly determine the marginal
covariance structure. It also provides a
conditional precision-weighting interpretation
of the proposed adjustment directions.
The canonical Gaussian representation then
translates the low-rank precision component
into covariate-derived adjustment scores.
Together, these results establish a structural
connection between precision-based adjustment
and conventional factor adjustment.

Our theoretical development establishes how
the accuracy of the estimated low-rank precision
component determines the accuracy of the
adjustment-score space and residualized design.
By analyzing the resulting perturbations of
the partial-likelihood score and profiled
information matrix, we obtain coefficient
estimation guarantees and signed support
recovery under suitable regularity and
minimum-signal conditions.
The profiled information formulation further
highlights the importance of preserving
information along sparse coefficient directions
when constructing the adjustment space.

The numerical results demonstrate complementary
advantages across dependence structures.
LVGGM-Cox achieves selection performance
comparable to Cox--Lasso when active covariates
form a densely connected conditional-dependence
group, while improving upon FarmHazard-L.
Under factor-driven dependence, it retains
the improvements in exact support recovery
and false discovery rates associated with
conventional factor adjustment.
Together, these findings illustrate the
flexibility of precision-derived adjustment
across distinct sources of covariate
dependence.

The METABRIC analysis further demonstrates
the potential of the proposed approach for
high-dimensional genomic applications.
LVGGM-Cox selected approximately 29\% fewer
genes than FarmHazard-L and 40\% fewer than
Cox--Lasso in the full-data fits, while the
three methods achieved comparable mean
held-out discrimination. These results
highlight the practical value of precision-based
adjustment for obtaining compact gene signatures.

The sparse precision component also provides
a natural basis for incorporating network
information into survival models.
The simulation results distinguish the
contribution of precision-based adjustment
from that of additional graph regularization.
In particular, the principal selection
improvements were achieved through
adjustment-space construction.
This distinction highlights that modeling
covariate dependence and imposing smoothness
on regression coefficients serve different
statistical purposes.

Several directions arise from this work.
The precision-based construction can be
extended to other high-dimensional regression
models with structured covariate dependence.
Further developments include adaptive
adjustment-space selection, signed or
heterogeneous network penalties, and joint
theoretical analysis of precision estimation
and network-regularized regression.
Extensions to larger genomic panels and
independent clinical cohorts would further
develop the application of precision-based
adjustment in survival analysis.

\section*{Supplementary Material}
This supplement provides details of the
network-regularized extension of LVGGM-Cox,
and proofs of the theoretical results.

\bibliographystyle{plainnat}
\bibliography{refs}

\newpage

\begin{table}[htbp]
	\centering
	\caption{Mean simulation performance over 500 repetitions
		in Scenario A.}
	\label{tab:sim-A}
	\begingroup                        
	\small
	\setlength{\tabcolsep}{4pt}
	\renewcommand{\arraystretch}{0.80}
	\begin{tabular}{lccccc}
		\toprule
		Method & TPR & FDR & Exact & Selected & C-index \\
		\midrule
		\multicolumn{6}{l}{$p=200$} \\
		\midrule
		LVGGM-Cox       & 0.9983 & 0.0842 & 0.518 & 6.626 & 0.8533 \\
		LVGGM-Cox+Graph & 0.9977 & 0.0849 & 0.514 & 6.628 & 0.8533 \\
		FarmHazard-L    & 0.9983 & 0.0882 & 0.502 & 6.660 & 0.8543 \\
		Cox-Lasso       & 0.9987 & 0.0842 & 0.506 & 6.620 & 0.8554 \\
		\midrule
		\multicolumn{6}{l}{$p=300$} \\
		\midrule
		LVGGM-Cox       & 0.9977 & 0.0763 & 0.562 & 6.562 & 0.8530 \\
		LVGGM-Cox+Graph & 0.9977 & 0.0776 & 0.550 & 6.570 & 0.8531 \\
		FarmHazard-L    & 0.9973 & 0.0771 & 0.554 & 6.568 & 0.8536 \\
		Cox-Lasso       & 0.9983 & 0.0780 & 0.546 & 6.576 & 0.8546 \\
		\bottomrule
	\end{tabular}
	\endgroup

	\caption{Mean simulation performance over 500 repetitions
		in Scenario B.}
	\label{tab:sim-B}
	\begingroup                        
	\small
	\setlength{\tabcolsep}{4pt}
	\renewcommand{\arraystretch}{0.80}
	\begin{tabular}{lccccc}
		\toprule
		Method & TPR & FDR & Exact & Selected & C-index \\
		\midrule
		\multicolumn{6}{l}{$p=200$} \\
		\midrule
		LVGGM-Cox       & 1.0000 & 0.0450 & 0.716 & 6.328 & 0.9247 \\
		LVGGM-Cox+Graph & 1.0000 & 0.0440 & 0.722 & 6.320 & 0.9253 \\
		FarmHazard-L    & 0.9077 & 0.1585 & 0.388 & 6.548 & 0.9112 \\
		Cox-Lasso       & 1.0000 & 0.0361 & 0.752 & 6.254 & 0.9264 \\
		\midrule
		\multicolumn{6}{l}{$p=300$} \\
		\midrule
		LVGGM-Cox       & 1.0000 & 0.0365 & 0.768 & 6.264 & 0.9251 \\
		LVGGM-Cox+Graph & 1.0000 & 0.0352 & 0.774 & 6.254 & 0.9257 \\
		FarmHazard-L    & 0.9853 & 0.0758 & 0.592 & 6.476 & 0.9193 \\
		Cox-Lasso       & 1.0000 & 0.0349 & 0.772 & 6.250 & 0.9261 \\
		\bottomrule
	\end{tabular}
	\endgroup
	
	\par\vspace{0.5em}
	
	\caption{Mean simulation performance over 500 repetitions
		in Scenario C.}
	\label{tab:sim-C}
	\begingroup                        
	\small
	\setlength{\tabcolsep}{4pt}
	\renewcommand{\arraystretch}{0.80}
	\begin{tabular}{lccccc}
		\toprule
		Method & TPR & FDR & Exact & Selected & C-index \\
		\midrule
		\multicolumn{6}{l}{$p=200$} \\
		\midrule
		LVGGM-Cox       & 0.9920 & 0.1548 & 0.294 & 7.214 & 0.9108 \\
		LVGGM-Cox+Graph & 0.9920 & 0.1532 & 0.296 & 7.196 & 0.9109 \\
		FarmHazard-L    & 0.9937 & 0.1571 & 0.256 & 7.238 & 0.9124 \\
		Cox-Lasso       & 0.9977 & 0.3462 & 0.064 & 9.744 & 0.9187 \\
		\midrule
		\multicolumn{6}{l}{$p=300$} \\
		\midrule
		LVGGM-Cox       & 0.9830 & 0.1428 & 0.306 & 7.078  & 0.9075 \\
		LVGGM-Cox+Graph & 0.9827 & 0.1431 & 0.308 & 7.076  & 0.9076 \\
		FarmHazard-L    & 0.9853 & 0.1423 & 0.286 & 7.062  & 0.9088 \\
		Cox-Lasso       & 0.9957 & 0.3647 & 0.052 & 10.128 & 0.9165 \\
		\bottomrule
	\end{tabular}
	\endgroup
\end{table}

\begin{table}[htbp]
	\centering
	\caption{Mean simulation performance over 500 repetitions
		in Scenario D.}
	\label{tab:sim-D}
	\begingroup                        
	\small
	\setlength{\tabcolsep}{4pt}
	\renewcommand{\arraystretch}{0.80}
	\begin{tabular}{lccccc}
		\toprule
		Method & TPR & FDR & Exact & Selected & C-index \\
		\midrule
		\multicolumn{6}{l}{$p=200$} \\
		\midrule
		LVGGM-Cox       & 1.0000 & 0.1315 & 0.388 & 7.072  & 0.9513 \\
		LVGGM-Cox+Graph & 1.0000 & 0.1324 & 0.380 & 7.076  & 0.9513 \\
		FarmHazard-L    & 1.0000 & 0.1275 & 0.400 & 7.034  & 0.9513 \\
		Cox-Lasso       & 1.0000 & 0.5957 & 0.000 & 15.772 & 0.9576 \\
		\midrule
		\multicolumn{6}{l}{$p=300$} \\
		\midrule
		LVGGM-Cox       & 1.0000 & 0.1369 & 0.354 & 7.102  & 0.9509 \\
		LVGGM-Cox+Graph & 1.0000 & 0.1389 & 0.350 & 7.122  & 0.9510 \\
		FarmHazard-L    & 1.0000 & 0.1348 & 0.368 & 7.090  & 0.9509 \\
		Cox-Lasso       & 1.0000 & 0.6122 & 0.000 & 16.486 & 0.9577 \\
		\bottomrule
	\end{tabular}
	\endgroup
	
	\caption{Mean simulation performance over 500 repetitions
		in Scenario E.}
	\label{tab:sim-E}
	\begingroup                        
	\small
	\setlength{\tabcolsep}{4pt}
	\renewcommand{\arraystretch}{0.80}
	\begin{tabular}{lccccc}
		\toprule
		Method & TPR & FDR & Exact & Selected & C-index \\
		\midrule
		\multicolumn{6}{l}{$p=200$} \\
		\midrule
		LVGGM-Cox       & 1.0000 & 0.1154 & 0.418 & 6.904 & 0.9282 \\
		LVGGM-Cox+Graph & 1.0000 & 0.1135 & 0.422 & 6.886 & 0.9282 \\
		FarmHazard-L    & 1.0000 & 0.1253 & 0.382 & 6.990 & 0.9270 \\
		Cox-Lasso       & 1.0000 & 0.1146 & 0.424 & 6.900 & 0.9282 \\
		\midrule
		\multicolumn{6}{l}{$p=300$} \\
		\midrule
		LVGGM-Cox       & 1.0000 & 0.1122 & 0.408 & 6.866 & 0.9274 \\
		LVGGM-Cox+Graph & 1.0000 & 0.1089 & 0.426 & 6.844 & 0.9273 \\
		FarmHazard-L    & 1.0000 & 0.1144 & 0.414 & 6.888 & 0.9262 \\
		Cox-Lasso       & 1.0000 & 0.1129 & 0.406 & 6.872 & 0.9274 \\
		\bottomrule
	\end{tabular}
	\endgroup
\end{table}

\begin{table}[htbp]
	\centering
	\caption{Out-of-sample C-index over 200 repeated train--test splits.}
	\label{tab:out_of_sample_cindex}
	\begingroup
	\small
	\setlength{\tabcolsep}{4pt}
	\renewcommand{\arraystretch}{0.80}
	\begin{tabular}{lccc}
		\toprule
		& LVGGM-Cox & FarmHazard-L & Cox-Lasso \\
		\midrule
		Average            & 0.6018 & 0.6002 & 0.5976 \\
		Standard deviation & 0.0237 & 0.0236 & 0.0240 \\
		\bottomrule
	\end{tabular}
	\endgroup
\end{table}

\begin{table}[htbp]
	\centering
	\caption{Genes selected by at least one method and their estimated coefficients}
	\label{tab:selected_genes_all}
	
	\begingroup
	\setlength{\tabcolsep}{1pt}
	\renewcommand{\arraystretch}{0.95}
	\resizebox{\textwidth}{!}{%
		\begin{tabular}{@{}lrrr@{\hspace{5pt}}lrrr@{\hspace{5pt}}lrrr@{}}
			\toprule
			Gene & LVGGM-Cox & FarmHazard-L & Cox-Lasso &
			Gene & LVGGM-Cox & FarmHazard-L & Cox-Lasso &
			Gene & LVGGM-Cox & FarmHazard-L & Cox-Lasso \\
			\midrule
			LARP1    & --      & --      &  0.0197 &
			HACD3    &  0.0597 &  0.0655 &  0.0645 &
			TMEM132A & --      & -0.0239 & --      \\
			PPIL3    & -0.0121 & -0.0408 & -0.0583 &
			RBBP8    & --      & --      & -0.0153 &
			KIT      & -0.0295 & --      & --      \\
			STAT5A   & --      & -0.0146 & -0.0260 &
			TBATA    &  0.0874 &  0.0526 &  0.0621 &
			TXNIP    & --      &  0.0392 & --      \\
			EZR      &  0.0493 &  0.0451 &  0.0644 &
			MYORG    &  0.0657 &  0.0340 &  0.0429 &
			NELFE    &  0.0445 & --      &  0.0266 \\
			USP30    & --      &  0.0120 &  0.0266 &
			INTS10   & --      & -0.0219 & -0.0177 &
			F12      & --      & --      &  0.0138 \\
			RALGAPB  &  0.0438 & --      & --      &
			CEACAM5  &  0.0524 &  0.0707 &  0.0737 &
			WEE2-AS1 & -0.0763 & -0.0558 & -0.0645 \\
			AK3      & --      & --      & -0.0113 &
			SRFBP1   & --      &  0.0260 &  0.0381 &
			ATP5F1B  &  0.0227 &  0.0352 &  0.0447 \\
			N4BP2L1  & --      &  0.0301 & --      &
			CFL1     & --      &  0.0152 &  0.0267 &
			SLC7A2   & --      & -0.0421 & -0.0542 \\
			CATSPERB & --      &  0.0159 &  0.0235 &
			KLRC3    & -0.0437 & -0.0784 & -0.0776 &
			TUBA3E   & --      & --      & -0.0118 \\
			UTP23    & --      &  0.0181 &  0.0272 &
			COX7B2   &  0.0630 &  0.0627 &  0.0714 &
			ANGPT2   &  0.1005 &  0.1346 &  0.1403 \\
			GSTK1    &  0.0189 & --      & --      &
			ADCY3    &  0.0809 & --      & --      &
			H4C3     & --      & --      &  0.0167 \\
			LRFN5    & --      & --      & -0.0152 &
			IDNK     & --      & --      & -0.0183 &
			LDHA     & --      &  0.0162 &  0.0193 \\
			TBC1D24  & -0.0188 & --      & --      &
			MYL7     & --      & -0.0404 & -0.0499 &
			H2BC7    &  0.0416 &  0.0409 &  0.0503 \\
			GLA      & --      & --      & -0.0166 &
			SPATA4   & --      & -0.0329 & -0.0415 &
			FRZB     & --      &  0.0119 & --      \\
			FAF2     & --      &  0.0313 &  0.0358 &
			IL17B    & --      & --      & -0.0136 &
			PDGFD    & --      &  0.0165 & --      \\
			CLIC6    & --      & --      & -0.0150 &
			ENC1     &  0.0505 &  0.1319 &  0.1238 &
			DPP3     & -0.0146 & -0.0278 & --      \\
			FLT3     & --      & -0.0252 & -0.0254 &
			DIO2     & --      & -0.0744 & -0.0894 &
			CLEC3A   &  0.0133 &  0.0521 &  0.0556 \\
			CCND2    & -0.0444 & --      & -0.0368 &
			C2orf74  & -0.0348 & -0.0308 & -0.0408 &
			EXT1     &  0.0602 & --      & --      \\
			YTHDF1   & --      & -0.0102 & --      &
			MBOAT2   & --      &  0.0177 &  0.0153 &
			GAL3ST4  &  0.0179 &  0.0878 &  0.0904 \\
			WNT7B    &  0.0169 & --      & --      &
			CPNE1    &  0.0424 & --      &  0.0189 &
			&         &         &         \\
			\bottomrule
		\end{tabular}%
	}
	\endgroup
	\par\vspace{3pt}
	\parbox{\textwidth}{%
		\footnotesize\raggedright
		Note: A gene is classified as selected when the absolute value of its estimated coefficient exceeds 0.01. ``--'' indicates that the coefficient did not exceed this threshold; it does not necessarily indicate an exactly zero coefficient.\par
	}
\end{table}

\clearpage

\begin{center}
	{\Large\bfseries
		Supplementary Material for\\[0.5em]
		``Low-Rank Precision-Based Adjustment for Variable Selection
		in Cox Regression''\par}
\end{center}

\vspace{1em}

% Reset counters
\setcounter{section}{0}
\renewcommand{\thesection}{S\arabic{section}}

This supplement provides details of the
network-regularized extension of LVGGM-Cox and
proofs of the theoretical results.
Unless otherwise stated, notation and
estimators follow the definitions in the
main text.

\section{Network-Regularized Extension}
\label{sec:graph_extension}

The main LVGGM-Cox estimator uses the
estimated low-rank precision component to
construct the adjustment space. The estimated
sparse precision component additionally
provides a conditional-dependence network
among observed covariates.

In this section, we describe an optional
extension that incorporates this network
through a graph-Laplacian penalty.
The extension allows us to examine whether
network-based coefficient regularization
provides benefits beyond precision-based
adjustment alone.

\noindent\textbf{Network Construction.}
\label{subsec:lvgm_sparse_interpretation}

Nonzero off-diagonal entries of the sparse component
represent conditional dependence given the remaining
observed covariates and the latent variables.
For the fitted network, define the edge weights by
$$
\widehat w_{jk}
=
\frac{|\widehat S_{jk}|}
{\sqrt{\widehat S_{jj}\widehat S_{kk}}},
\qquad j\ne k,
\qquad
\widehat w_{jj}=0.
$$
These weights are the absolute conditional
partial correlations implied by the estimated
sparse precision component.
Let
$$
\widehat W=(\widehat w_{jk}),
\qquad
\widehat D=
\operatorname{diag}
(\widehat d_1,\ldots,\widehat d_p),
$$
where
$
\widehat d_j=\sum_{k=1}^{p}\widehat w_{jk}.
$
The normalized graph Laplacian is
$$
\widehat{\mathcal L}_{\mathrm{norm}}
=
\widehat D^{-1/2}
(\widehat D-\widehat W)
\widehat D^{-1/2}.
$$
For isolated nodes, the corresponding diagonal
entries of $\widehat D^{-1/2}$ are defined
to be zero.

\medskip

\noindent\textbf{Graph Penalty and Extended Estimator.}

Following the network-constrained regularization
approach of \citet{li2008network}, we use the
quadratic penalty
$$
\beta^\top\widehat{\mathcal L}_{\mathrm{norm}}\beta
=
\sum_{j<k:\,\widehat w_{jk}>0}
\widehat w_{jk}
\left(
\frac{\beta_j}{\sqrt{\widehat d_j}}
-
\frac{\beta_k}{\sqrt{\widehat d_k}}
\right)^2.
$$
It encourages similar degree-scaled coefficients
across connected covariates and leaves isolated
nodes unpenalized. The penalty acts on the
residualized coefficient vector, while the network
is estimated from the covariates before residualization.

Adding this penalty to the main criterion gives
the graph-regularized estimator
$$
\begin{aligned}
	(\widehat\alpha_{\mathrm G},\widehat\beta_{\mathrm G})
	\in
	\underset{\alpha\in\mathbb R^{q_n},\,
		\beta\in\mathbb R^p}{\operatorname{argmin}}
	\Bigl\{
	&-\frac1n
	\ell_n(\widetilde Z\alpha+\widehat R\beta)
	+\lambda_1\|\beta\|_1
	+\frac{\lambda_{\mathrm G}}2
	\beta^\top\widehat{\mathcal L}_{\mathrm{norm}}\beta
	\Bigr\},
	\qquad
	\lambda_1,\lambda_{\mathrm G}\geq0.
\end{aligned}
$$
The Lasso penalty promotes sparsity, whereas the
graph penalty encourages coefficient smoothness.
The additional penalty preserves convexity because
the graph Laplacian is positive semidefinite.

The two components of the proposed framework
serve distinct statistical purposes.
Precision-based adjustment accounts for shared
covariate variation, whereas the graph penalty
encourages similarity of degree-scaled regression
coefficients across connected covariates.
We evaluate the incremental contribution of
this smoothness assumption separately, including
zero among the candidate graph-penalty values.
Setting $\lambda_{\mathrm G}=0$ recovers
LVGGM-Cox, the estimator analyzed in the
following section.

\section{Proofs of Theoretical Results}
\label{sec:supp-proofs}

\begin{assumption}
	\label{ass:lvgm_event}
	
	Suppose that $\operatorname{rank}(L^*)=r$,
	$1\leq r<p$, and
	$\lambda_r^*=\lambda_r(L^*)>0$.
	There exist deterministic nonnegative sequences
	$\delta_{L,n}$ such that
	$$
	\mathcal E_{\mathrm{LV},n}
	=
	\left\{
	\|\widehat L-L^*\|_{\mathrm{op}}\leq\delta_{L,n}
	\right\}
	$$
	satisfies $P(\mathcal E_{\mathrm{LV},n})\to1$.
	Moreover, writing
	$e_{L,n}:=\delta_{L,n}/\lambda_r^*$,
	assume that $e_{L,n}\to0$.
\end{assumption}

Write
$$
L^*=U_r^*\Lambda_r^*(U_r^*)^\top,
\qquad
\Lambda_r^*
=\operatorname{diag}(\lambda_1^*,\ldots,\lambda_r^*),
$$
where $\lambda_1^*\geq\cdots\geq\lambda_r^*>0$
and $\lambda_{r+1}(L^*)=0$.

\begin{assumption}
	\label{ass:eigengap}
	The deterministic threshold $\tau_L=\tau_{L,n}$ satisfies
	$\delta_{L,n}<\tau_L<\lambda_r^*-\delta_{L,n}$
	for all sufficiently large $n$.
\end{assumption}

\begin{lemma}
	\label{lem:rank_recovery}
	Define
	$\widehat r
	=\sum_{j=1}^p\mathbf 1\{\lambda_j(\widehat L)>\tau_L\}$. 
	Under Assumptions~\ref{ass:lvgm_event} and~\ref{ass:eigengap},
	$P(\widehat r=r)\to1$.
\end{lemma}

\begin{proof}
	On $\mathcal E_{\mathrm{LV},n}$, Weyl's inequality (see also \cite[Chapter II, \S~6, Example~6.12]{kato1966perturbation}
	by letting the exponent tend to infinity) gives
	$
	\max_{1\leq j\leq p}
	|\lambda_j(\widehat L)-\lambda_j(L^*)|
	\leq \|\widehat L-L^*\|_{\mathrm{op}} \leq\delta_{L,n}
	$.
	Consequently,
	$\lambda_j(\widehat L)
	\geq\lambda_r^*-\delta_{L,n}>\tau_L$
	for $j\leq r$, whereas
	$\lambda_j(\widehat L)
	\leq\delta_{L,n}<\tau_L$
	for $j>r$.
	Hence $\widehat r=r$ on
	$\mathcal E_{\mathrm{LV},n}$.
	Since $P(\mathcal E_{\mathrm{LV},n})\to1$,
	the result follows. 
	
\end{proof}

\begin{lemma}
	\label{lem:deterministic_factor_alignment}
	
	Let $L=AA^\top$, $\widetilde L=\widetilde A\widetilde A^\top$
	be rank-$r$
	positive semidefinite matrices, and let 
	$
	\varepsilon=\|\widetilde L-L\|_{\mathrm{op}}.
	$
	If
	$
	\varepsilon\leq c\lambda_r(L)
	$
	for a sufficiently small universal constant
	$c$,
	then
	$$
	\|P_{\widetilde A}-P_A\|_{\mathrm{op}}
	\leq
	C\frac{\varepsilon}{\lambda_r(L)}.
	$$
	Moreover, there exists an orthogonal matrix
	$Q_A\in\mathbb R^{r\times r}$
	such that
	$$
	\|\widetilde A-AQ_A\|_{\mathrm{op}}
	\leq
	C\left\{
	\frac{\sqrt{\lambda_1(L)}\,\varepsilon}{\lambda_r(L)}
	+
	\frac{\varepsilon}{\sqrt{\lambda_r(L)}}
	\right\}.
	$$
\end{lemma}

\begin{proof}
	Write $
	L=U\Lambda U^\top$, $\widetilde L=\widetilde U\widetilde\Lambda\widetilde U^\top$,
	where both eigenvector matrices have orthonormal columns. Set
	$
	P=P_A=UU^\top$ and $
	\widetilde P=P_{\widetilde A}
	=\widetilde U\widetilde U^\top.
	$
	First, decompose
	$$
	P-\widetilde P
	=(I_p-\widetilde P)P-\widetilde P(I_p-P).
	$$
	Since $(I_p-\widetilde P)\widetilde L=0$,
	$$
	\begin{aligned}
		\|(I_p-\widetilde P)P\|_{\mathrm{op}}
		=\|(I_p-\widetilde P)U\|_{\mathrm{op}}
		=\|(I_p-\widetilde P)(L-\widetilde L)
		U\Lambda^{-1}\|_{\mathrm{op}}
		\leq \frac{\varepsilon}{\lambda_r(L)}.
	\end{aligned}
	$$
	Interchanging the roles of $L$ and $\widetilde L$ gives
	$$
	\|\widetilde P(I_p-P)\|_{\mathrm{op}}
	=\|(I_p-P)\widetilde P\|_{\mathrm{op}}
	\leq\frac{\varepsilon}{\lambda_r(\widetilde L)}.
	$$
	Weyl's inequality gives
	$
	\lambda_r(\widetilde L)
	\geq \lambda_r(L)-\varepsilon
	\geq (1-c)\lambda_r(L).
	$
	Hence, by the triangle inequality,
	
	$$
	\|P-\widetilde P\|_{\mathrm{op}}
	\leq
	\left(1+\frac{1}{1-c}\right)
	\frac{\varepsilon}{\lambda_r(L)}
	\leq C\frac{\varepsilon}{\lambda_r(L)}.
	$$
	This proves the projector bound.

	For factor alignment, let
	$A^\dagger=(A^\top A)^{-1}A^\top$ and
	$M=A^\dagger\widetilde A$.
	Then $AM=P\widetilde A$, and thus
	$
	\widetilde A=(I_p-P)\widetilde A+AM.
	$
	The first term satisfies
	$$
	\begin{aligned}
		\|(I_p-P)\widetilde A\|_{\mathrm{op}}
		=\|(I_p-P)\widetilde P\widetilde A\|_{\mathrm{op}}
		\leq
		\|P-\widetilde P\|_{\mathrm{op}}
		\|\widetilde A\|_{\mathrm{op}}
		\leq
		C\frac{\sqrt{\lambda_1(L)}\,\varepsilon}
		{\lambda_r(L)}.
	\end{aligned}
	$$
	
	Next, we show that $M$ is close to an orthogonal matrix.
	Since $AM=P\widetilde A$, we have
	$
	AMM^\top A^\top
	=P\widetilde A\widetilde A^\top P
	=P\widetilde L P
	$. On the other hand, $PA=A$ and $L=AA^\top$ imply
	$
	AA^\top=PLP
	$. Subtracting the two identities yields
	$$
	A(MM^\top-I_r)A^\top
	=P(\widetilde L-L)P.
	$$
	Since $A^\dagger A=I_r$ and $P=AA^\dagger$,
	we have $A^\dagger P=A^\dagger AA^\dagger=A^\dagger$.
	Taking transposes and using $P^\top=P$ also gives
	$P(A^\dagger)^\top=(A^\dagger)^\top$.
	Thus, premultiplying the preceding identity by $A^\dagger$
	and postmultiplying it by $(A^\dagger)^\top$ gives
	$$
	\begin{aligned}
		MM^\top-I_r
		=A^\dagger P(\widetilde L-L)P(A^\dagger)^\top
		=A^\dagger(\widetilde L-L)(A^\dagger)^\top.
	\end{aligned}
	$$
	
	Finally, because
	$
	\|A^\dagger\|_{\mathrm{op}}
	=\frac{1}{\sigma_r(A)}
	=\frac{1}{\sqrt{\lambda_r(L)}},
	$
	we obtain, with $\eta=\varepsilon/\lambda_r(L)$,
	$$
	\|MM^\top-I_r\|_{\mathrm{op}}
	\leq \|A^\dagger\|_{\mathrm{op}}^2
	\|\widetilde L-L\|_{\mathrm{op}}
	\leq \eta\leq c<1.
	$$
	
	Since $\|MM^\top-I_r\|_{\mathrm{op}}\leq\eta<1$,
	the matrix $MM^\top$ is positive definite. Set
	$B=(MM^\top)^{1/2}$ and $Q_A=B^{-1}M$.
	Then $Q_AQ_A^\top=I_r$, so $Q_A$ is orthogonal
	and $M=BQ_A$.
	
	From the identity above,
	$
	A(MM^\top-I_r)
	=P(\widetilde L-L)(A^\dagger)^\top,
	$ and hence
	$$
	\|A(MM^\top-I_r)\|_{\mathrm{op}}
	\leq\frac{\varepsilon}{\sqrt{\lambda_r(L)}}.
	$$
	Since $B-I_r=(MM^\top-I_r)(B+I_r)^{-1}$
	and $\lambda_{\min}(B)\geq\sqrt{1-\eta}$,
	$$
	\begin{aligned}
		\|A(M-Q_A)\|_{\mathrm{op}}
		&=\|A(MM^\top-I_r)(B+I_r)^{-1}Q_A\|_{\mathrm{op}}\\
		&\leq
		\frac{\varepsilon}
		{\sqrt{\lambda_r(L)}(1+\sqrt{1-\eta})}
		\leq\frac{\varepsilon}{\sqrt{\lambda_r(L)}}.
	\end{aligned}
	$$
	
	Combining this with the previously established bound on
	$\|(I_p-P)\widetilde A\|_{\mathrm{op}}$ gives
	$$
	\begin{aligned}
		\|\widetilde A-AQ_A\|_{\mathrm{op}}
		&\leq
		\|(I_p-P)\widetilde A\|_{\mathrm{op}}
		+\|A(M-Q_A)\|_{\mathrm{op}}\\
		&\leq
		C\left\{
		\frac{\sqrt{\lambda_1(L)}\,\varepsilon}{\lambda_r(L)}
		+\frac{\varepsilon}{\sqrt{\lambda_r(L)}}
		\right\}.
	\end{aligned}
	$$
	
\end{proof}

\begin{theorem}[Recovery of the low-rank precision loading space]
	\label{thm:factor_space_perturbation}
	Under Assumptions \ref{ass:lvgm_event} and \ref{ass:eigengap},
	let
	$
	\widehat L_r
	=\widehat U_r\widehat\Lambda_r\widehat U_r^\top,$ $\widehat A
	=\widehat U_r\widehat\Lambda_r^{1/2},
	$ where $\widehat L_r$ is the rank-$r$ truncation of $\widehat L$.
	On the event $\{\widehat r=r\}$, there exist a fixed constant $C<\infty$ and an orthogonal matrix
	$Q_n\in\mathbb R^{r\times r}$ such that, with probability tending to one,
	$$
	\|\widehat A-A^*Q_n\|_{\mathrm{op}}\leq Ca_n,
	\qquad
	\|P_{\widehat A}-P_{A^*}\|_{\mathrm{op}}\leq Ce_{L,n},
	$$
	where
	$
	a_n
	=\frac{\sqrt{\lambda_1^*}\,\delta_{L,n}}{\lambda_r^*}
	+\frac{\delta_{L,n}}{\sqrt{\lambda_r^*}}.
	$
	
\end{theorem}

\begin{proof}
	On $\mathcal E_{\mathrm{LV},n}$,
	Weyl's inequality gives
	$
	\lambda_{r+1}(\widehat L)
	\leq
	\delta_{L,n}.
	$
	Hence
	$$
	\|\widehat L_r-L^*\|_{\mathrm{op}}
	\leq
	\|\widehat L_r-\widehat L\|_{\mathrm{op}}
	+
	\|\widehat L-L^*\|_{\mathrm{op}}
	\leq
	2\delta_{L,n}.
	$$
	Because
	\ensuremath{\delta_{L,n}/\lambda_r^*\to0},
	the small-perturbation condition in Lemma
	\ref{lem:deterministic_factor_alignment}
	holds with probability tending to one. Applying that lemma with
	\ensuremath{L=L^*}
	and
	\ensuremath{\widetilde L=\widehat L_r}
	gives both conclusions. 
\end{proof}

Let
$
Z^*=-XA^*$,
$
\widehat Z=-X\widehat A\in\mathbb R^{n\times\widehat r}
$
be the oracle and estimated adjustment-score matrices, respectively,
and set $q_n=\operatorname{rank}(\widehat Z).$
For $q_n>0$, take the thin SVD of $\widehat Z$:
$
\widehat Z
=U_{Z,\mathrm{eff}}D_{Z,\mathrm{eff}}V_{Z,\mathrm{eff}}^\top.
$ Define
$$
\widetilde Z
=\widehat ZV_{Z,\mathrm{eff}}
=U_{Z,\mathrm{eff}}D_{Z,\mathrm{eff}},
\qquad
\widetilde A=\widehat AV_{Z,\mathrm{eff}}.
$$
Then $\widetilde Z=-X\widetilde A$,
$\operatorname{rank}(\widetilde Z)=q_n$, and
$\operatorname{col}(\widetilde Z)=\operatorname{col}(\widehat Z)$.
The score-space projector is
$
P_{\widetilde Z}
=U_{Z,\mathrm{eff}}U_{Z,\mathrm{eff}}^\top.
$ Define
$$
\overline Z=\sqrt n\,U_{Z,\mathrm{eff}},
\qquad
Q_{Z,n}=\sqrt n\,D_{Z,\mathrm{eff}}^{-1}.
$$
Then $\overline Z^\top\overline Z/n=I_{q_n}$,
$P_{\overline Z}=P_{\widetilde Z}$, and
$\overline Z=\widetilde ZQ_{Z,n}$.

For $q_n=0$, treat $\widetilde Z$, $\widetilde A$, and
$\overline Z$ as zero-column matrices and set both projectors to zero.

Define the oracle and estimated residualized designs by
$$
R^*=(I_n-P_{Z^*})X,
\qquad
\widehat R=(I_n-P_{\widetilde Z})X.
$$

\begin{assumption}
	\label{ass:restricted_design}
	
	Let
	$
	\mathcal U_n=\operatorname{span}(U_r^*,\widehat U_r).
	$
	On the rank-recovery event, $\dim(\mathcal U_n)\leq 2r$.
	There exist constants $0<c_X<C_X<\infty$ such that,
	with probability tending to one,
	$$
	c_X\|v\|_2^2
	\leq
	\frac1n\|Xv\|_2^2
	\leq
	C_X\|v\|_2^2
	\qquad
	\text{for every }v\in\mathcal U_n.
	$$
	
	There is a constant $M_X<\infty$ such that, with probability
	tending to one,
	$$
	\max_{1\leq j\leq p}
	\frac{\|X_{\cdot j}\|_2}{\sqrt n}
	\leq M_X.
	$$
	
	The nonzero eigenvalues of $L^*$ satisfy
	$$
	\frac{\lambda_1^*}{\lambda_r^*}\leq\kappa_L
	$$
	for a constant $\kappa_L<\infty$.

\end{assumption}

\begin{theorem}[Recovery of the adjustment space]
	\label{thm:first_stage_bridge}
	
	Under Assumptions \ref{ass:lvgm_event}, \ref{ass:eigengap},
	and \ref{ass:restricted_design},
	$$
	P(q_n=r)\longrightarrow1.
	$$
	Let $U_Z^*$ be an orthonormal basis of
	$\operatorname{col}(Z^*)$ and set
	$\overline Z^*=\sqrt n\,U_Z^*$.
	There exist a fixed constant $C_{\mathrm{br}}<\infty$
	and an orthogonal matrix
	$O_n\in\mathbb R^{r\times r}$ such that,
	with probability tending to one,
	$$
	\|P_{\widetilde Z}-P_{Z^*}\|_{\mathrm{op}}
	\leq C_{\mathrm{br}}h_n,
	\qquad
	\frac1{\sqrt n}
	\|\overline Z-\overline Z^*O_n\|_{\mathrm{op}}
	\leq C_{\mathrm{br}}h_n.
	$$
	Furthermore,
	$$
	\max_{1\leq j\leq p}
	\frac{\|\widehat R_{\cdot j}-R_{\cdot j}^*\|_2}{\sqrt n}
	\leq C_{\mathrm{br}}M_Xh_n,
	\qquad
	\max_{1\leq j\leq p}
	\frac{\|\widehat R_{\cdot j}\|_2}{\sqrt n}
	\leq M_X
	$$
	with probability tending to one. Here
	$
	h_n
	:=\frac{a_n}{\sqrt{\lambda_r^*}}
	=
	\frac{\sqrt{\lambda_1^*}\,\delta_{L,n}}{(\lambda_r^*)^{3/2}}
	+
	\frac{\delta_{L,n}}{\lambda_r^*}=O(e_{L,n}).
	$
\end{theorem}

\begin{proof}
	Work on the intersection of the high-probability events in
	Theorem~\ref{thm:factor_space_perturbation} and
	Assumption~\ref{ass:restricted_design}.
	For the $Q_n$ from
	Theorem~\ref{thm:factor_space_perturbation}, the columns of
	$\widehat A-A^*Q_n$ lie in $\mathcal U_n$. Thus
	$$
	\frac1{\sqrt n}\|\widehat Z-Z^*Q_n\|_{\mathrm{op}}
	\leq \sqrt{C_X}\|\widehat A-A^*Q_n\|_{\mathrm{op}}
	\leq C\sqrt{C_X}\,a_n.
	$$
	The lower restricted design bound gives
	$
	\frac{\sigma_r(Z^*)}{\sqrt n}
	\geq
	\sqrt{c_X}\,\sigma_r(A^*)
	=
	\sqrt{c_X\lambda_r^*}.
	$
	Hence
	$$
	\frac{\|\widehat Z-Z^*Q_n\|_{\mathrm{op}}}
	{\sigma_r(Z^*)}
	\leq
	C\sqrt{\frac{C_X}{c_X}}\,h_n
	\longrightarrow0.
	$$
	On the rank-recovery event, $\widehat Z$ has
	$r$ columns. Weyl's inequality thus implies
	$\sigma_r(\widehat Z)>0$ with probability tending to one,
	so $q_n=r$. Since $P_{Z^*Q_n}=P_{Z^*}$ and
	$P_{Z^*Q_n}=(Z^*Q_n)(Z^*Q_n)^\dagger$, while
	$(I-P_{\widehat Z})\widehat Z=0$, we have
	$$
	(I-P_{\widehat Z})P_{Z^*Q_n}
	=-(I-P_{\widehat Z})
	(\widehat Z-Z^*Q_n)(Z^*Q_n)^\dagger.
	$$
	By the triangle inequality and Wedin's equal-rank projector
	lemma \cite[Section 4, Eq.~(4.2)]{wedin1972perturbation},
	$$
	\begin{aligned}
		\|P_{\widehat Z}-P_{Z^*}\|_{\mathrm{op}}
		\leq 2\|(I-P_{\widehat Z})P_{Z^*Q_n}\|_{\mathrm{op}}
		\leq
		\frac{2\|\widehat Z-Z^*Q_n\|_{\mathrm{op}}}
		{\sigma_r(Z^*)}
		\leq 2C\sqrt{\frac{C_X}{c_X}}\,h_n.
	\end{aligned}
	$$
	Since $\operatorname{col}(\widetilde Z)
	=\operatorname{col}(\widehat Z)$ on $\{q_n=r\}$,
	the projector conclusion follows.
	
	Let $U=U_{Z,\mathrm{eff}}$ and $V=U_Z^*$. Write
	$V^\top U=L\operatorname{diag}(s_1,\ldots,s_r)R^\top$, and set
	\(O_n=LR^\top\) and $s_{\min}=\min_i s_i$. Then
	$$
	\begin{aligned}
		\|U-VO_n\|_{\mathrm{op}}^2
		=2(1-s_{\min})
		\leq 2(1-s_{\min}^2)
		=2\|(I_n-VV^\top)U\|_{\mathrm{op}}^2
		\leq 2\|P_{\widetilde Z}-P_{Z^*}\|_{\mathrm{op}}^2.
	\end{aligned}
	$$
	Since
	$\overline Z=\sqrt n\,U$ and $\overline Z^*=\sqrt n\,V$,
	the normalized-basis conclusion follows by multiplying the bound
	by $\sqrt n$.

	By Assumption~\ref{ass:restricted_design} and the projector bound above,
	$$
	\max_{1\leq j\leq p}
	\frac{\|\widehat R_{\cdot j}-R_{\cdot j}^*\|_2}{\sqrt n}\leq
	\|P_{\widetilde Z}-P_{Z^*}\|_{\mathrm{op}}
	\max_{1\leq j\leq p}
	\frac{\|X_{\cdot j}\|_2}{\sqrt n}
	\leq
	2C\sqrt{\frac{C_X}{c_X}}\,M_Xh_n.
	$$
	Moreover, since
	$
	\|\widehat R_{\cdot j}\|_2\leq\|X_{\cdot j}\|_2,
	$
	the same assumption gives
	$
	\max_{1\leq j\leq p}
	\frac{\|\widehat R_{\cdot j}\|_2}{\sqrt n}
	\leq M_X
	$
	with probability tending to one.
	The three bridge bounds therefore hold simultaneously with
	$C_{\mathrm{br}}=2\sqrt{2}C\sqrt{C_X/c_X}$.

\end{proof}

Let $\overline C=\frac{1}{n}\overline Z^\top X.$
Since
$
\overline Z^\top\overline Z=nI_{q_n}$ and
$\widehat R=(I_n-P_{\overline Z})X,$
we have the exact decomposition
$
X=\overline Z\overline C+\widehat R.
$
Consequently, for the true coefficient vector $\beta^*$,
define $\overline\alpha_n^*=\overline C\beta^*$.
Then
$
X\beta^*
=
\overline Z\overline\alpha_n^*
+
\widehat R\beta^*.
$
When $q_n=0$, the nuisance block is absent and
$\widehat R=X$.

For a transformed design $D=(Z,R)$, define the normalized negative
Cox partial log-likelihood by
$$
\begin{aligned}
	\mathcal L_n^D(\alpha,\beta)
	=
	-\frac1n\sum_{i=1}^n\int_0^\tau
	\Bigg[
	Z_i^\top\alpha+R_i^\top\beta
	-
	\log\left\{
	\sum_{j=1}^n Y_j(t)
	\exp\left(Z_j^\top\alpha+R_j^\top\beta\right)
	\right\}
	\Bigg]\,dN_i(t).
\end{aligned}
$$
The partially penalized estimator is
$$
(\widehat\alpha,\widehat\beta)
\in
\underset{\alpha\in\mathbb R^{q_n},\,\beta\in\mathbb R^p}
{\operatorname{argmin}}
\left\{
\mathcal L_n^{(\overline Z,\widehat R)}(\alpha,\beta)
+
\lambda_1\|\beta\|_1
\right\}.
$$

On the event $\{q_n=r\}$, let $O_n$ be the orthogonal alignment in Theorem \ref{thm:first_stage_bridge}
and define
$$
\check Z
=
\overline ZO_n^\top
\qquad
\check C
=
\frac1n\check Z^\top X,
\qquad
\check\alpha_n^*
=
\check C\beta^*.
$$

Exact residualization gives
$
X\beta^*
=
\check Z\check\alpha_n^*
+
\widehat R\beta^*.
$ The aligned generated and oracle designs are
$
\widehat D
=
\begin{pmatrix}
	\check Z & \widehat R
\end{pmatrix},
$
$
D^*
=
\begin{pmatrix}
	\overline Z^* & R^*
\end{pmatrix}.
$
Define the oracle nuisance coefficient by
$
\alpha_n^{\mathrm{or}}
=
\frac1n
(\overline Z^*)^\top X\beta^*.
$
Then
$
X\beta^*
=
\overline Z^* \alpha_n^{\mathrm{or}}
+
R^*\beta^*.
$
Thus the generated and oracle designs reproduce the same true
linear predictor at their corresponding true parameters.

Let
$
D=(Z,R),$
$
D_i=(Z_i^\top,R_i^\top)^{\top},
$
$
\theta^\top=(\alpha^\top,\beta^\top),
$
where $D_i^{\top}$ denotes the $i$th row of $D$. For $k=0,1,2$, define the risk-set quantities associated
with $D$ by
$$
S_{n,D}^{(k)}(t,\theta)
=
\frac1n
\sum_{i=1}^n
Y_i(t)\exp(D_i^\top\theta)D_i^{\otimes k},
$$
where
$
D_i^{\otimes0}=1,
$
$
D_i^{\otimes1}=D_i,
$
$
D_i^{\otimes2}=D_i D_i^{\top}.
$
Define the risk-set mean and covariance by
$$
\overline D_n(t,\theta)
=
\frac{S_{n,D}^{(1)}(t,\theta)}
{S_{n,D}^{(0)}(t,\theta)},
\qquad
\mathcal V_{n,D}(t,\theta)
=
\frac{S_{n,D}^{(2)}(t,\theta)}
{S_{n,D}^{(0)}(t,\theta)}
-
\overline D_n(t,\theta)
\overline D_n(t,\theta)^\top.
$$

The gradient and Hessian of the normalized negative Cox
partial log-likelihood are
$$
\nabla\mathcal L_n^D(\theta)
=
-\frac1n
\sum_{i=1}^n
\int_0^\tau
\{D_i-\overline D_n(t,\theta)\}
\,dN_i(t)
$$
and
$$
\nabla^2\mathcal L_n^D(\theta)
=
\frac1n
\sum_{i=1}^n
\int_0^\tau
\mathcal V_{n,D}(t,\theta)
\,dN_i(t).
$$

Now apply these definitions to the aligned generated design
$$
\widehat D=(\check Z,\widehat R),
\qquad
\widehat D_i
=
(\check Z_i^\top,\widehat R_i^\top)^{\top},
$$
at the parameter
$
(\theta_n^*)^\top
=
((\check\alpha_n^*)^\top,(\beta^*)^\top).
$
Exact residualization implies
$
\widehat D_i^{\top}\theta_n^*
=
X_i^\top\beta^*.
$
Define
$$
U_n
=
\nabla\mathcal L_n^{\widehat D}(\theta_n^*),
\qquad
\mathcal H_n
=
\nabla^2\mathcal L_n^{\widehat D}(\theta_n^*).
$$
Partition these quantities as
$$
U_n
=
\begin{pmatrix}
	U_{\alpha,n}\\
	U_{\beta,n}
\end{pmatrix},
\qquad
\mathcal H_n
=
\begin{pmatrix}
	H_{\alpha\alpha,n} & H_{\alpha\beta,n}\\
	H_{\beta\alpha,n} & H_{\beta\beta,n}
\end{pmatrix}.
$$
For brevity, write
$
A_n=H_{\alpha\alpha,n},
$
$
B_n=H_{\beta\alpha,n},
$
$
C_n=H_{\beta\beta,n}.
$
Define
$$
T_n=B_nA_n^{-1},
\qquad
J_n
=
C_n-B_nA_n^{-1}B_n^\top
=
H_{\beta\mid\alpha,n},
\qquad
V_n
=
U_{\beta,n}-T_nU_{\alpha,n}
=
U_{\beta\mid\alpha,n}.
$$
For the oracle design, apply the same definitions with
$
D^*=(\overline Z^*,R^*),
$
$
(\theta_n^{\mathrm{or}})^\top
=
((\alpha_n^{\mathrm{or}})^\top,(\beta^*)^\top).
$
Let
$
U_n^*
=
\nabla\mathcal L_n^{D^*}(\theta_n^{\mathrm{or}}),
$
$
\mathcal H_n^*
=
\nabla^2\mathcal L_n^{D^*}(\theta_n^{\mathrm{or}}),
$
with $T_n^*$, $J_n^*$, and $V_n^*$ defined from their
oracle score and Hessian blocks in the same way as above.

\begin{assumption}
	\label{ass:cox_bounds}
	
	The first-stage construction is outcome-free.
	Each counting process
	$N_i$
	records at most one failure, there are no simultaneous failures,
	and the subject-specific martingales are conditionally orthogonal
	given
	$X$.
	The risk indicators are predictable and take values in
	$\{0,1\}$.
	
	There are a fixed constant
	$C_\Lambda<\infty$
	and deterministic sequences
	$$
	B_{\eta,n}\geq1,
	\qquad
	C_{\pi,n}\geq1,
	\qquad
	K_{Z,n}^*,K_{R,n}^*<\infty
	$$
	such that, with probability tending to one,
	$$
	\int_0^\tau\lambda_0^*(t)\,dt
	\leq
	C_\Lambda,
	\qquad
	\max_i\exp(X_i^\top\beta^*)
	\leq
	B_{\eta,n},
	$$
	$$
	\max_i\|\overline Z_i^*\|_2
	\leq
	K_{Z,n}^*,
	\qquad
	\max_{i,j}|R_{ij}^*|
	\leq
	K_{R,n}^*.
	$$
	At every observed failure time, the true risk-set weights
	$$
	\pi_i(t)
	=
	\frac{Y_i(t)\exp(X_i^\top\beta^*)}
	{\sum_{\ell=1}^n Y_\ell(t)\exp(X_\ell^\top\beta^*)},
	\qquad
	\max_i\pi_i(t)\leq\frac{C_{\pi,n}}n.
	$$

\end{assumption}

\begin{lemma}[Concentration of the Cox score]
	\label{lem:score_concentration}
	
	Under Assumptions
	\ref{ass:lvgm_event},
	\ref{ass:eigengap},
	\ref{ass:restricted_design},
	and
	\ref{ass:cox_bounds},
	
	there exists a fixed constant
	$
	C_U<\infty
	$
	such that
	$$
	P\left\{
	\|U_{\beta,n}\|_\infty
	\leq
	C_U\zeta_{\beta,n}^{\mathrm{br}},
	\quad
	\|U_{\alpha,n}\|_\infty
	\leq
	C_U\zeta_{\alpha,n}^{\mathrm{br}}
	\right\}
	\longrightarrow1.
	$$
	
	Here $t_n\to\infty$
	is a deterministic sequence, and
	$
	\ell_{\beta,n}
	=
	\log(2p)+t_n,
	$
	$
	\ell_{\alpha,n}
	=
	\log(2r)+t_n.
	$
	Define
	$
	K_{Z,n}^{\mathrm{br}}
	=
	K_{Z,n}^*
	+
	C_{\mathrm{br}}\sqrt n\,h_n,
	$
	$
	K_{R,n}^{\mathrm{br}}
	=
	K_{R,n}^*
	+
	C_{\mathrm{br}}\sqrt n\,M_Xh_n.
	$
	Finally, set
	$
	\zeta_{\beta,n}^{\mathrm{br}}
	=
	\sqrt{
		\frac{B_{\eta,n}\ell_{\beta,n}}n
	}
	+
	K_{R,n}^{\mathrm{br}}
	\frac{\ell_{\beta,n}}n
	$
	and
	$
	\zeta_{\alpha,n}^{\mathrm{br}}
	=
	\sqrt{
		\frac{B_{\eta,n}\ell_{\alpha,n}}n
	}
	+
	K_{Z,n}^{\mathrm{br}}
	\frac{\ell_{\alpha,n}}n.
	$
	
\end{lemma}

\begin{proof}
	
	At the true transformed parameter,
	$
	\widehat D_i^\top\theta_n^*
	=
	X_i^\top\beta^*.
	$
	Define
	$$
	M_i(t)
	=
	N_i(t)
	-
	\int_0^t
	Y_i(u)\lambda_0^*(u)
	\exp(X_i^\top\beta^*)\,du.
	$$
	The score has the martingale representation
	$$
	U_n
	=
	-\frac1n
	\sum_{i=1}^n
	\int_0^\tau
	\{
	\widehat D_i-\overline D_n(t)
	\}\,dM_i(t),
	$$
	where $\overline D_n(t)$
	is the risk-set weighted mean at the true linear predictor.
	
	For a fixed column $d$ of $\widehat D$, the predictable quadratic variation of the corresponding martingale at time $\tau$ is
	$$
	\frac1{n^2}
	\int_0^\tau
	\lambda_0^*(t)
	\sum_i
	Y_i(t)e^{X_i^\top\beta^*}
	\{d_i-\overline d(t)\}^2\,dt.
	$$
	
	The weighted variance identity implies
	$$
	\sum_i Y_i(t)e^{X_i^\top\beta^*}
	\{d_i-\overline d(t)\}^2
	\leq
	\sum_i Y_i(t)e^{X_i^\top\beta^*}d_i^2
	\leq
	B_{\eta,n}\|d\|_2^2.
	$$
	
	Consequently, if
	$
	\Lambda_0(\tau)
	=
	\int_0^\tau \lambda_0^*(t)\,dt
	\leq C_\Lambda,
	$
	the martingale associated with $d$ has predictable quadratic variation bounded by
	$
	\langle U_d\rangle_\tau
	\leq
	\frac{C_\Lambda B_{\eta,n}}{n^2}\|d\|_2^2.
	$
	Every column of $\check Z$ has squared norm $n$. Since
	residualization is an orthogonal projection,
	$
	\|\widehat R_{\cdot j}\|_2
	\leq
	\|X_{\cdot j}\|_2
	\leq
	\sqrt n\,M_X.
	$
	Thus, on the stated events, the predictable quadratic
	variations of the $\beta$-score and
	$\alpha$-score coordinates are bounded,
	respectively, by
	$$
	v_{\beta,n}
	=
	\frac{C_\Lambda B_{\eta,n}M_X^2}{n},
	\qquad
	v_{\alpha,n}
	=
	\frac{C_\Lambda B_{\eta,n}}{n}.
	$$
	
	By Theorem \ref{thm:first_stage_bridge}, with probability
	tending to one,
	$
	\max_i\|\check Z_i\|_\infty
	\leq K_{Z,n}^{\mathrm{br}},
	$
	$
	\max_{i,j}|\widehat R_{ij}|
	\leq K_{R,n}^{\mathrm{br}}.
	$
	Since failures are not simultaneous and each risk-set mean
	is a weighted average of the corresponding design values,
	the jumps of the $\beta$-score and
	$\alpha$-score coordinates are bounded,
	respectively, by
	$$
	b_{\beta,n}
	=
	\frac{2K_{R,n}^{\mathrm{br}}}{n},
	\qquad
	b_{\alpha,n}
	=
	\frac{2K_{Z,n}^{\mathrm{br}}}{n}.
	$$
	
	Let $\mathcal E_n$ denote the event on which the stated
	design and risk bounds hold. For a score coordinate
	corresponding to a column $d$, let $v$ and $b$ denote
	the applicable bounds from
	$(v_{\beta,n},b_{\beta,n})$ or
	$(v_{\alpha,n},b_{\alpha,n})$.
	The continuous-time Freedman--Bernstein inequality for
	martingales \cite{van1995exponential} gives,
	for some fixed constant $K>0$ and every $s>0$,
	$$
	P\bigl(\{|U_d|\geq s\}\cap\mathcal E_n\bigr)
	\leq
	2\exp\left\{-\frac{s^2}{2(v+Kbs)}\right\}.
	$$
	For $x>0$, set
	$
	s=\sqrt{2vx}+2Kbx.
	$
	Since
	$
	s^2-2x(v+Kbs)
	=
	2Kbx\sqrt{2vx}
	\geq 0,
	$
	it follows that
	$$
	P\left(
	\left\{|U_d|\geq
	\sqrt{2vx}+2Kbx\right\}
	\cap\mathcal E_n
	\right)
	\leq 2e^{-x}.
	$$
	
	Choose a fixed constant $C_U$ satisfying
	$
	C_U\geq
	\max\left\{
	\sqrt{2C_\Lambda}\,M_X,\,
	\sqrt{2C_\Lambda},\,
	4K
	\right\}.
	$
	By the bounds obtained above and the definitions of
	$\zeta_{\beta,n}^{\mathrm{br}}$ and
	$\zeta_{\alpha,n}^{\mathrm{br}}$,
	$$
	\sqrt{2v_{\beta,n}\ell_{\beta,n}}
	+2Kb_{\beta,n}\ell_{\beta,n}
	\leq C_U\zeta_{\beta,n}^{\mathrm{br}},
	\qquad
	\sqrt{2v_{\alpha,n}\ell_{\alpha,n}}
	+2Kb_{\alpha,n}\ell_{\alpha,n}
	\leq C_U\zeta_{\alpha,n}^{\mathrm{br}}.
	$$
	Applying the coordinatewise bound with
	$x=\ell_{\beta,n}$ and $x=\ell_{\alpha,n}$,
	respectively, and taking a union bound yields
	$$
	\begin{aligned}
		&P\left\{
		\|U_{\beta,n}\|_\infty
		>C_U\zeta_{\beta,n}^{\mathrm{br}}
		\ \text{or}\
		\|U_{\alpha,n}\|_\infty
		>C_U\zeta_{\alpha,n}^{\mathrm{br}}
		\right\}\\
		&\qquad\leq
		P(\mathcal E_n^c)
		+2p e^{-\ell_{\beta,n}}
		+2r e^{-\ell_{\alpha,n}}\\
		&\qquad=
		P(\mathcal E_n^c)+2e^{-t_n}
		\longrightarrow 0.
	\end{aligned}
	$$
	This proves the claim.

\end{proof}

\begin{lemma}[Perturbation of the Cox Hessian]
	\label{lem:hessian_bridge}
	
	Under Assumptions
	\ref{ass:lvgm_event},
	\ref{ass:eigengap},
	\ref{ass:restricted_design},
	and
	\ref{ass:cox_bounds},	
	$$
	\|\mathcal H_n-\mathcal H_n^*\|_{\max}
	=
	O_P(\varepsilon_{H,n}).
	$$
	where $
	\varepsilon_{H,n}
	=
	C_{\pi,n}(1+M_X)^2(h_n+h_n^2).$
	
\end{lemma}

\begin{proof}
	The generated and oracle true parameters yield the same
	linear predictor and hence the same risk-set weights. Define
	$$
	\mathcal C_n(t)
	=
	\operatorname{diag}\{\pi(t)\}
	-
	\pi(t)\pi(t)^\top,
	\qquad
	G_n
	=
	\frac1n\int_0^\tau
	\mathcal C_n(t)\,d\overline N(t),
	\qquad
	\overline N(t)=\sum_{i=1}^n N_i(t).
	$$
	Thus
	$
	\mathcal H_n=\widehat D^\top G_n\widehat D,
	$
	$
	\mathcal H_n^*=(D^*)^\top G_nD^*.
	$
	At observed failure times,
	$$
	0\preceq\mathcal C_n(t)
	\preceq\operatorname{diag}\{\pi(t)\},
	\qquad
	\|\mathcal C_n(t)\|_{\mathrm{op}}
	\leq\frac{C_{\pi,n}}n.
	$$
	Since $\overline N(\tau)\leq n$, it follows that
	$
	\|G_n\|_{\mathrm{op}}\leq\frac{C_{\pi,n}}n.
	$
	
	Let $E_D=\widehat D-D^*$. On the first-stage bridge
	event, which has probability tending to one,
	$$
	\max_a\|(E_D)_{\cdot a}\|_2
	\leq C_{\mathrm{br}}\sqrt n(1+M_X)h_n,
	\qquad
	\max_a\|D^*_{\cdot a}\|_2
	\leq\sqrt n(1+M_X).
	$$
	Expanding
	$
	\mathcal H_n-\mathcal H_n^*
	=
	E_D^\top G_nD^*
	+
	(D^*)^\top G_nE_D
	+
	E_D^\top G_nE_D
	$
	and applying the preceding bounds entrywise gives
	$$
	\begin{aligned}
		\|\mathcal H_n-\mathcal H_n^*\|_{\max}
		&\leq
		\|G_n\|_{\mathrm{op}}
		\left[
		2\max_a\|(E_D)_{\cdot a}\|_2
		\max_b\|D^*_{\cdot b}\|_2
		+
		\left(\max_a\|(E_D)_{\cdot a}\|_2\right)^2
		\right]\\
		&\leq
		C C_{\pi,n}(1+M_X)^2(h_n+h_n^2)
		=
		O_P(\varepsilon_{H,n}).
	\end{aligned}
	$$ 
\end{proof}

\begin{assumption}
	\label{ass:oracle_regular}
	
	Let
	$\mathcal S=\operatorname{supp}(\beta^*),$
	$s=|\mathcal S|.$ There exist fixed constants
	$c_\alpha,\kappa_S>0$, $0<\mu<1/2$,
	and finite constants $C_\alpha^*,C_{\mathcal S}^*,C_T^*,C_Q^*$
	such that, with probability tending to one,
	$$
	\lambda_{\min}(A_n^*)
	\geq
	2c_\alpha,
	\qquad
	\|(A_n^*)^{-1}\|_\infty
	\leq
	C_\alpha^*,
	\qquad
	\lambda_{\min}(J_{n,\mathcal S \mathcal S}^*)
	\geq
	2\kappa_{\mathcal S},
	\qquad
	\|(J_{n,\mathcal S \mathcal S}^*)^{-1}\|_\infty
	\leq
	C_{\mathcal S}^*,
	$$
	and
	$$
	\|J_{n,\mathcal S^c\mathcal S}^*(J_{n,\mathcal S \mathcal S}^*)^{-1}\|_\infty
	\leq
	1-2\mu,
	\qquad
	\|(A_n^*)^{-1}H_{\alpha \mathcal S,n}^*\|_{\mathrm{op}}
	\leq
	C_Q^*,
	\qquad
	\|T_n^*\|_\infty
	\leq
	C_T^*
	$$

\end{assumption}

\begin{theorem}[Stability of the profiled Cox information]
	\label{thm:cox_transfer}
	
	Suppose that Lemma
	\ref{lem:hessian_bridge}
	and Assumption
	\ref{ass:oracle_regular}
	hold.
	If $r\varepsilon_{H,n}\longrightarrow0,$ $s\varepsilon_{H,n}
	\longrightarrow0,$
	then
	$$
	\|J_n-J_n^*\|_{\max}
	=
	O_P(\varepsilon_{H,n}).
	$$
	Moreover, there exist fixed finite constants
	$C_T,C_Q<\infty$
	such that, with probability tending to one, all of the following
	bounds hold:
	$$
	\lambda_{\min}(A_n)
	\geq
	c_\alpha,
	\qquad
	\|A_n^{-1}\|_\infty
	\leq
	2C_\alpha^*,
	\qquad
	\lambda_{\min}(J_{n,\mathcal S\mathcal S})
	\geq
	\kappa_S,
	\qquad
	\|J_{n,\mathcal S\mathcal S}^{-1}\|_\infty
	\leq
	2C_S^*,
	$$
	and
	$$
	\|J_{n,\mathcal S^c \mathcal S}J_{n,\mathcal S \mathcal S}^{-1}\|_\infty
	\leq
	1-\mu,
	\qquad
	\|A_n^{-1}H_{\alpha \mathcal S,n}\|_{\mathrm{op}}
	\leq
	C_Q,
	\qquad
	\|T_n\|_\infty
	\leq
	C_T.
	$$

\end{theorem}

\begin{proof}
	Write $E_A=A_n-A_n^*,$ $E_B=B_n-B_n^*,$ $E_C=C_n-C_n^*.$
	By Lemma
	\ref{lem:hessian_bridge},
	all three max norms are
	$O_P(\varepsilon_{H,n})$.
	Therefore,
	$
	\|E_A\|_{\mathrm{op}}
	\leq
	r\|E_A\|_{\max}
	=
	O_P(r\varepsilon_{H,n})
	=
	o_P(1).
	$
	Weyl's inequality transfers the nuisance eigenvalue bound.
	
	Furthermore,
	$
	\|(A_n^*)^{-1}E_A\|_\infty
	\leq
	C_\alpha^*r\|E_A\|_{\max}
	=
	o_P(1).
	$
	A Neumann-series argument yields
	$
	\|A_n^{-1}\|_\infty
	\leq
	2C_\alpha^*
	$
	with probability tending to one.
	
	Define $F_n=E_B-T_n^*E_A.$
	The oracle bound on $T_n^*$ implies
	$
	\|F_n\|_{\max}
	=
	O_P(\varepsilon_{H,n}),
	$
	$
	\|F_n\|_\infty
	=
	O_P(r\varepsilon_{H,n}).
	$
	Since
	$
	B_n
	=
	T_n^*A_n+F_n,
	$
	we have
	$
	T_n-T_n^*
	=
	F_nA_n^{-1}.
	$
	Consequently,
	$$
	\|T_n-T_n^*\|_\infty
	=
	O_P(r\varepsilon_{H,n})
	=
	o_P(1),
	$$
	which transfers the bound on $T_n$.
	
	An exact expansion gives
	$$
	\begin{aligned}
		J_n-J_n^*
		=
		E_C
		-
		E_B(T_n^*)^\top
		-
		T_n^*E_B^\top
		+
		T_n^*E_A(T_n^*)^\top
		-
		F_nA_n^{-1}F_n^\top.
	\end{aligned}
	$$
	Using the oracle row-sum bound on $T_n^*$, the first four terms have max norm
	$O_P(\varepsilon_{H,n})$.
	For the last term,
	$
	\|F_nA_n^{-1}F_n^\top\|_{\max}
	\leq
	\|F_nA_n^{-1}\|_\infty
	\|F_n\|_{\max}
	=
	O_P(r\varepsilon_{H,n}^2).
	$
	Since
	$r\varepsilon_{H,n}\to0$,
	it follows that
	$$
	\|J_n-J_n^*\|_{\max}
	=
	O_P(\varepsilon_{H,n}).
	$$
	
	On the active set,
	$
	\|J_{n,\mathcal S\mathcal S}-J_{n,\mathcal S\mathcal S}^*\|_{\mathrm{op}}
	\leq
	s\|J_n-J_n^*\|_{\max}
	=
	o_P(1).
	$
	Weyl's inequality transfers the active eigenvalue bound.
	Similarly,
	$
	\|(J_{n,\mathcal S \mathcal S}^*)^{-1}(J_{n,\mathcal S \mathcal S}-J_{n,\mathcal S \mathcal S}^*)\|_\infty
	=
	o_P(1),
	$
	so another Neumann-series argument gives
	$$
	\|J_{n,\mathcal S \mathcal S}^{-1}\|_\infty
	\leq
	2C_S^*
	$$
	with probability tending to one.
	
	For irrepresentability, write $A_{\mathcal S}=J_{n,\mathcal S \mathcal S},$ $A_{\mathcal S}^*=J_{n,\mathcal S\mathcal S}^*,$
	and $B_{\mathcal S}=J_{n,\mathcal S^c \mathcal S},$ $B_{\mathcal S}^*=J_{n,\mathcal S^c\mathcal S}^*.$
	Then
	$$
	B_{\mathcal S}A_{\mathcal S}^{-1}-B_{\mathcal S}^*(A_{\mathcal S}^*)^{-1}
	=
	(B_{\mathcal S}-B_{\mathcal S}^*)A_{\mathcal S}^{-1}
	+
	B_{\mathcal S}^*(A_{\mathcal S}^*)^{-1}
	(A_{\mathcal S}^*-A_{\mathcal S})A_{\mathcal S}^{-1}.
	$$
	The row-sum norm of this difference is
	$
	O_P(s\varepsilon_{H,n})
	=
	o_P(1).
	$
	The oracle margin
	$1-2\mu$
	therefore transfers to
	$1-\mu$.
	
	Finally, define
	$Q_n=A_n^{-1}H_{\alpha \mathcal S,n},$ $
	Q_n^*=(A_n^*)^{-1}H_{\alpha \mathcal S,n}^*.$
	The identity
	$$
	Q_n-Q_n^*
	=
	A_n^{-1}
	\{
	H_{\alpha \mathcal S,n}-H_{\alpha \mathcal S,n}^*
	-
	E_AQ_n^*
	\}
	$$
	implies
	$
	\|Q_n-Q_n^*\|_{\mathrm{op}}
	=
	O_P\{
	(\sqrt{rs}+r)\varepsilon_{H,n}
	\}.
	$
	Because
	$
	\sqrt{rs}
	\leq
	\frac{r+s}{2},
	$
	the preceding rate converges to zero under the stated scaling
	conditions. This transfers the bound on $Q_n$
	and completes the proof. 
\end{proof}

Define the bridge-adjusted partial-score rate
$
\omega_n^{\mathrm{br}}
=
\zeta_{\beta,n}^{\mathrm{br}}
+
C_T\zeta_{\alpha,n}^{\mathrm{br}}.
$
Lemma
\ref{lem:score_concentration}
and Theorem
\ref{thm:cox_transfer}
imply that there exists a fixed constant
$C_0<\infty$ such that
$$
P\left\{
\|V_n\|_\infty
\leq
C_0\omega_n^{\mathrm{br}}
\right\}
\longrightarrow1.
$$
This explicit high-probability statement is used in the
variable-selection argument below.

For a perturbation
$
\Delta=(\Delta_\alpha^\top,\Delta_\beta^\top)^\top,
$
define
$
d_n(\Delta)
=
\|\Delta_\alpha\|_2
+
\|\Delta_\beta\|_1.
$
Let the full gradient remainder be
$$
\begin{aligned}
	E_n(\Delta)
	=
	\nabla\mathcal L_n^{\widehat D}(\theta_n^*+\Delta)
	-
	U_n
	-
	\mathcal H_n\Delta
	=
	\bigl(E_{\alpha,n}(\Delta)^\top,\,
	E_{\beta,n}(\Delta)^\top\bigr)^\top.
\end{aligned}
$$

\begin{assumption}
	\label{ass:local_cox}
	
	There exist deterministic sequences
	$\rho_n>0$ and $L_n\geq0$
	such that, with probability tending to one, uniformly over
	$
	\Delta_{\beta,S^c}=0,
	$
	$
	d_n(\Delta)\leq\rho_n,
	$
	the remainders satisfy
	$$
	\|A_n^{-1}E_{\alpha,n}(\Delta)\|_2
	\leq
	L_nd_n(\Delta)^2,
	\qquad
	\|E_{\beta,n}(\Delta)-T_nE_{\alpha,n}(\Delta)\|_\infty
	\leq
	L_nd_n(\Delta)^2.
	$$
	
	Choose
	$
	\lambda_1
	=
	C_\lambda\omega_n^{\mathrm{br}}
	$
	for a fixed constant
	$C_\lambda>0$,
	and define
	$
	b_n
	=
	\sqrt r\,\zeta_{\alpha,n}^{\mathrm{br}}
	+
	s\lambda_1.
	$
	The sequences satisfy
	$$
	b_n\longrightarrow0,
	\qquad
	\frac{b_n}{\rho_n}\longrightarrow0,
	\qquad
	L_nb_n^2=o(\lambda_1).
	$$
	
\end{assumption}

\begin{theorem}[Estimation and variable selection]
	\label{thm:end_to_end}
	
	Suppose that Assumptions
	\ref{ass:lvgm_event},
	\ref{ass:eigengap},
	\ref{ass:restricted_design},
	\ref{ass:cox_bounds},
	\ref{ass:oracle_regular},
	and
	\ref{ass:local_cox}
	hold, and that
	$
	r\varepsilon_{H,n}
	\longrightarrow0,
	$
	$
	s\varepsilon_{H,n}
	\longrightarrow0.
	$
	Let
	$
	\lambda_1
	=
	C_\lambda\omega_n^{\mathrm{br}},
	$
	where $C_\lambda$
	is sufficiently large relative to
	$C_0$
	and the irrepresentability margin
	$\mu$.
	
	Then, with probability tending to one,
	the partially penalized Cox problem with
	the effective score basis admits a unique
	finite global minimizer.
	
	The coefficient estimator $\widehat\beta$ satisfies
	$$
	\|\widehat\beta-\beta^*\|_\infty
	=
	O_P(\lambda_1),
	\qquad
	\|\widehat\beta-\beta^*\|_2
	=
	O_P(\sqrt s\,\lambda_1),
	\qquad
	\|\widehat\beta-\beta^*\|_1
	=
	O_P(s\lambda_1).
	$$
	
	Moreover,
	$
	P\{
	\operatorname{supp}(\widehat\beta)
	\subseteq \mathcal S
	\}
	\longrightarrow1.
	$
	If
	$
	\frac{\beta_{\min}}{\lambda_1}
	\longrightarrow\infty,
	$
	$
	\beta_{\min}
	=
	\min_{j\in S}|\beta_j^*|,
	$
	then
	$$
	P\{
	\operatorname{sign}(\widehat\beta)
	=
	\operatorname{sign}(\beta^*)
	\}
	\longrightarrow1.
	$$
	
\end{theorem}

\begin{proof}
	Work on the events where the score, transferred information,
	and local remainder bounds hold. Their probabilities tend to one.
	All constants below are independent of
	$n.$
	
	First, restrict the problem to
	$\beta_{\mathcal S^c}=0.$
	Define the active Hessian
	$$
	\mathcal H_{\mathrm{act},n}
	=
	\begin{pmatrix}
		A_n & H_{\alpha \mathcal S,n}\\
		H_{\mathcal S\alpha,n} & H_{\mathcal S\mathcal S,n}
	\end{pmatrix}.
	$$
	The nuisance eigenvalue and active Schur-complement bounds imply
	that
	$\mathcal H_{\mathrm{act},n}$
	is positive definite.
	
	We construct a restricted solution without assuming that it lies
	in the local neighborhood. For an active perturbation
	$v=(v_\alpha,v_{\mathcal S}),$
	set its inactive $\beta$-coordinates to zero. Let
	$\mathcal T_n(v)$
	be the unique minimizer over
	$u=(u_\alpha,u_{\mathcal S})$
	of
	$$
	\begin{aligned}
		\frac12
		u^\top\mathcal H_{\mathrm{act},n}u
		+
		\{
		U_{\mathrm{act},n}
		+
		E_{\mathrm{act},n}(v)
		\}^\top u
		+
		\lambda_1\|\beta_{\mathcal S}^*+u_{\mathcal S}\|_1.
	\end{aligned}
	$$
	The positive definite quadratic term ensures a finite, unique
	minimizer. We will show that this map has a fixed point in a local ball; at such a point, its KKT equations coincide with those of the original restricted problem.
	
	Let $u=\mathcal T_n(v)$. Following the KKT characterization
	in Section~2.2 of \cite{huang2013oracle}, its optimality
	conditions are
	$$
	0
	=
	U_{\alpha,n}
	+
	A_nu_\alpha
	+
	H_{\alpha \mathcal S,n}u_{\mathcal S}
	+
	E_{\alpha,n}(v)
	$$
	and
	$$
	0
	=
	U_{S,n}
	+
	H_{S\alpha,n}u_\alpha
	+
	H_{\mathcal S\mathcal S,n}u_{\mathcal S}
	+
	E_{S,n}(v)
	+
	\lambda_1z_{\mathcal S},
	$$
	where
	$\|z_S\|_\infty\leq1.$
	Eliminating the nuisance component gives
	$$
	\begin{aligned}
		J_{n,\mathcal S\mathcal S}u_{\mathcal S}
		=
		-
		\Big[
		V_{n,\mathcal S}
		+
		\lambda_1z_{\mathcal S}
		+
		E_{\mathcal S,n}(v)
		-
		H_{\mathcal S\alpha,n}A_n^{-1}E_{\alpha,n}(v)
		\Big].
	\end{aligned}
	$$
	Thus
	$
	\|u_{\mathcal S}\|_\infty
	\leq
	C\{
	\omega_n^{\mathrm{br}}
	+
	\lambda_1
	+
	L_nd_n(v)^2
	\}.
	$
	Since
	$\lambda_1=C_\lambda\omega_n^{\mathrm{br}},$
	this becomes
	$$
	\|u_{\mathcal S}\|_\infty
	\leq
	C\{
	\lambda_1+L_nd_n(v)^2
	\}.
	$$
	
	The nuisance equation gives
	$$
	u_\alpha
	=
	-
	A_n^{-1}U_{\alpha,n}
	-
	A_n^{-1}H_{\alpha \mathcal S,n}u_{\mathcal S}
	-
	A_n^{-1}E_{\alpha,n}(v).
	$$
	Using
	$\|A_n^{-1}\|_{\mathrm{op}}\leq c_\alpha^{-1},$
	the score bound, and the transferred cross-block bound, we obtain
	$$
	\begin{aligned}
		\|u_\alpha\|_2
		\leq
		C\sqrt r\,\zeta_{\alpha,n}^{\mathrm{br}}
		+
		C\sqrt s\{
		\lambda_1+L_nd_n(v)^2
		\}
		+
		L_nd_n(v)^2.
	\end{aligned}
	$$
	Therefore, for fixed constants $C_1,C_2,$
	$$
	d_n\{\mathcal T_n(v)\}
	\leq
	C_1b_n
	+
	C_2(s+1)L_nd_n(v)^2.
	$$
	
	Choose a fixed $M>2C_1$
	and define the compact convex set
	$$
	\mathcal B_n
	=
	\left\{
	v:
	v_{\beta,\mathcal S^c}=0,
	\quad
	d_n(v)\leq Mb_n
	\right\}.
	$$
	Because $b_n/\rho_n\to0,$
	this set lies in the local neighborhood for all sufficiently
	large $n.$
	Also,
	$
	(s+1)L_nM^2b_n^2
	=
	o(s\lambda_1)
	=
	o(b_n),
	$
	where $s\geq1$
	is used. Hence $\mathcal T_n$ maps $\mathcal B_n$
	into itself for all sufficiently large $n$
	on the stated events.
	
	The original restricted penalized objective attains a minimum
	on the compact set $\mathcal B_n.$ Let $\widehat\Delta$
	be a minimizer. By the preceding bounds, $\mathcal T_n(\widehat\Delta)\in\mathcal B_n.$
	At $\widehat\Delta,$ the quadratic objective defining the map and the original restricted objective have the same directional derivatives. If $\mathcal T_n(\widehat\Delta)\neq\widehat\Delta,$
	strict convexity of the quadratic objective gives a negative
	directional derivative toward $\mathcal T_n(\widehat\Delta),$
	contradicting the minimality of $\widehat\Delta$
	on the convex set. Hence 
	$\mathcal T_n(\widehat\Delta)=\widehat\Delta.$
	
	At this point,
	$
	U_n
	+
	\mathcal H_n\widehat\Delta
	+
	E_n(\widehat\Delta)
	=
	\nabla\mathcal L_n^{\widehat D}
	(\theta_n^*+\widehat\Delta).
	$
	The quadratic KKT equations are therefore the restricted
	likelihood KKT equations. This constructs a finite restricted
	solution in the local neighborhood.
	
	Since
	$d_n(\widehat\Delta)\leq Mb_n,$
	$
	L_nd_n(\widehat\Delta)^2
	=
	o(\lambda_1).
	$
	The active KKT bounds therefore give
	$$
	\|\widehat\Delta_{\mathcal S}\|_\infty
	=
	O(\lambda_1),
	\qquad
	\|\widehat\Delta_{\mathcal S}\|_2
	=
	O(\sqrt s\,\lambda_1),
	\qquad
	\|\widehat\Delta_\alpha\|_2
	=
	O\left\{
	\sqrt r\,\zeta_{\alpha,n}^{\mathrm{br}}
	+
	\sqrt s\,\lambda_1
	\right\}.
	$$
	
	Next, verify the inactive KKT conditions. Define
	$
	\mathcal R_n
	=
	E_{\beta,n}(\widehat\Delta)
	-
	T_nE_{\alpha,n}(\widehat\Delta).
	$
	The local assumption gives
	$
	\|\mathcal R_n\|_\infty
	=
	o(\lambda_1).
	$
	Eliminating $\widehat\Delta_\alpha$
	from the full gradient expansion using the nuisance KKT equation
	yields
	$$
	\nabla_\beta
	\mathcal L_n^{\widehat D}
	(\theta_n^*+\widehat\Delta)
	=
	V_n
	+
	J_{n,\cdot \mathcal S}\widehat\Delta_{\mathcal S}
	+
	\mathcal R_n.
	$$
	Let
	$
	\Gamma_n
	=
	J_{n,\mathcal S^c\mathcal S}J_{n,\mathcal S\mathcal S}^{-1}.
	$
	The inactive dual vector is
	$
	\widehat z_{\mathcal S^c}
	=
	-\lambda_1^{-1}
	\nabla_{\beta_{\mathcal S^c}}
	\mathcal L_n^{\widehat D}
	(\theta_n^*+\widehat\Delta).
	$
	By the active KKT equation,
	$$
	\begin{aligned}
		\widehat z_{\mathcal S^c}
		=
		\Gamma_n\widehat z_{\mathcal S}
		+
		\lambda_1^{-1}
		\{
		\Gamma_nV_{n,\mathcal S}
		-
		V_{n,S^c}
		\}
		+
		\lambda_1^{-1}
		\{
		\Gamma_n\mathcal R_{n,\mathcal S}
		-
		\mathcal R_{n,\mathcal S^c}
		\}.
	\end{aligned}
	$$
	Therefore,
	$
	\|\widehat z_{\mathcal S^c}\|_\infty
	\leq
	1-\mu
	+
	(2-\mu)\frac{C_0}{C_\lambda}
	+
	o(1).
	$
	Choose $C_\lambda$ so that
	$
	(2-\mu)\frac{C_0}{C_\lambda}
	\leq
	\frac{\mu}{3}.
	$
	The inactive dual norm is then strictly below one for all
	sufficiently large $n$
	on the stated events.
	
	The restricted solution satisfies the full KKT conditions and,
	by convexity, is a finite global minimizer. Strict inactive dual
	feasibility forces every global minimizer to have zero inactive
	coefficients. Moreover, the restricted Cox Hessian has the same
	nullspace at every finite parameter: the risk sets are fixed, and
	within each risk set, zero weighted variance is equivalent to a
	constant linear predictor, regardless of the positive weights.
	Its positive definiteness at the true transformed parameter
	therefore implies strict convexity of the restricted likelihood.
	Hence the restricted minimizer, and thus the global minimizer,
	is unique on the stated events.
	
	The restricted-solution bounds consequently apply to the global
	estimator, and
	$$
	P\{
	\operatorname{supp}(\widehat\beta)\subseteq \mathcal S
	\}
	\longrightarrow1.
	$$
	Returning from aligned nuisance coordinates to the original
	score basis does not change $\widehat\beta.$
	
	Finally, if $\beta_{\min}/\lambda_1\to\infty,$
	then
	$$
	\|\widehat\beta_{\mathcal S}-\beta_{\mathcal S}^*\|_\infty
	=
	o_P(\beta_{\min}).
	$$
	All active coefficients retain their signs with probability
	tending to one. Combined with the absence of inactive
	coefficients, this proves sign consistency. 
	
\end{proof}

\end{document}